\pdfoutput=1
\documentclass[11pt]{article}
\usepackage[T1]{fontenc}
\usepackage{lmodern,microtype}
\usepackage{amsmath,amssymb,amsthm}
\usepackage[margin=1.1in]{geometry}
\usepackage{xcolor}
\usepackage{booktabs}
\usepackage{tikz}
\usetikzlibrary{arrows.meta,fit,decorations.pathreplacing}
\usepackage[colorlinks=true,linkcolor=blue!50!black,citecolor=blue!50!black,urlcolor=blue!50!black]{hyperref}

\newtheorem{theorem}{Theorem}[section]
\newtheorem{proposition}[theorem]{Proposition}
\newtheorem{lemma}[theorem]{Lemma}
\newtheorem{corollary}[theorem]{Corollary}
\newtheorem{fact}[theorem]{Fact}
\theoremstyle{definition}
\newtheorem{definition}[theorem]{Definition}

\theoremstyle{remark}
\newtheorem{remark}[theorem]{Remark}

\DeclareMathOperator{\Tr}{Tr}
\DeclareMathOperator{\supp}{supp}
\newcommand{\id}{\mathrm{id}}
\newcommand{\LOCC}{\mathsf{LOCC}}
\newcommand{\LOCCone}{\mathsf{LOCC}^{\to}}
\newcommand{\SEP}{\mathsf{SEP}}
\newcommand{\PPT}{\mathsf{PPT}}
\newcommand{\QMA}{\mathsf{QMA}}
\newcommand{\M}{\mathcal M}
\newcommand{\T}{\mathcal T}
\newcommand{\F}{\mathcal F}
\newcommand{\D}{\mathcal D}
\newcommand{\cA}{\mathcal A}
\newcommand{\cB}{\mathcal B}
\newcommand{\cE}{\mathcal E}
\newcommand{\norm}[1]{\lVert #1\rVert}
\newcommand{\Exp}{\mathbb E}

\title{A Quantum de Finetti Theorem for Full LOCC}
\author{Fernando Granha Jeronimo\thanks{University of Illinois Urbana-Champaign. Email: \texttt{granha@illinois.edu}}
\and Pei Wu\thanks{The Pennsylvania State University. Email: \texttt{pei.wu@psu.edu}}
\and Haochen Xu\thanks{The Pennsylvania State University. Email: \texttt{hpx5065@psu.edu}}}
\date{\today}

\begin{document}
\maketitle

\begin{abstract}
We prove a quantum de Finetti theorem for fully interactive LOCC measurements, in which the parties
may keep quantum memory and communicate for any number of rounds. For every $N$-extendible state
$\rho_{AB}$ there is a separable state $\sigma_{AB}$ such that
\[
 \norm{\rho_{AB}-\sigma_{AB}}_{\LOCC}\ \le\ O\biggl(\sqrt{\frac{\log d_A}{N}}\biggr),
\]
where $d_A$ is the dimension of $A$. This extends the bound of Brand\~ao, Christandl and Yard
for $N$-extendible states from one-way to fully interactive LOCC.
More generally, if a state on $AB_1\cdots B_N$ is invariant under permutations of the $B$ systems,
then its marginal on $AB_1\cdots B_k$ is within LOCC distance
$O\bigl(\sqrt{k\log(d_Ad_B^{k-1})/N}\bigr)$ of a mixture of product states
$\sigma^A\otimes(\sigma^B)^{\otimes k}$, where $d_B$ is the dimension of each $B$ system. The same
bounds hold for separable measurements and, more generally, for measurements with
positive partial transpose (PPT). We also prove a two-sided version for states with a joint extension
that is separately exchangeable. Our main tool is a forging lemma. For every state $\omega_{ABC}$,
a channel acting on $C$ alone produces a substitute for $B$ that such measurements, up to a
partial transpose, cannot distinguish from $B$ by more than $I(A:B\mid C)$ in relative entropy.

As an application, polynomially many unentangled proofs do not help a verifier whose two-outcome
measurement is LOCC, separable, or PPT. For every polynomially bounded $k\ge2$,
$\QMA^{\LOCC}(k)=\QMA^{\SEP}(k)=\QMA^{\PPT}(k)=\QMA$.
\end{abstract}

\tableofcontents

\section{Introduction}\label{sec:intro}

De Finetti's theorem states that an infinite exchangeable sequence of random variables is a mixture
of independent and identically distributed sequences. Finite versions are due to Diaconis and
Freedman~\cite{DiaconisFreedman80}: if $(X_1,\dots,X_N)$ is exchangeable, then the distribution of
$(X_1,\dots,X_k)$ is close in total variation distance to a mixture of i.i.d.\ distributions, with an error
of order $k/N$ for a finite alphabet.
The quantum analogue concerns a state on $N$ copies of a system that is invariant under
permutations of the copies. We call such a state \emph{exchangeable}; its marginal on $k\ll N$ copies
is close to a mixture of product states $\sigma^{\otimes k}$. For infinite sequences this is due to St{\o}rmer~\cite{Stormer69} and to
Hudson and Moody~\cite{HudsonMoody76}, with an elementary proof by Caves, Fuchs and
Schack~\cite{CavesFuchsSchack02}; finite versions were established by K\"onig and
Renner~\cite{KonigRenner05} and by Christandl, K\"onig, Mitchison and Renner~\cite{CKMR07}.

These theorems are a quantitative form of the monogamy of entanglement. A state
$\rho_{AB}$ is \emph{$N$-extendible} if it is the marginal of a state on $AB_1\cdots B_N$ that is
invariant under permutations of the systems $B_1,\dots,B_N$. Every separable state is
$N$-extendible for all $N$, and a de Finetti theorem bounds the distance of an $N$-extendible state
from the set of separable states: a system that is correlated in the same way with $N$ others
cannot be highly entangled with any one of them. How close to separable an $N$-extendible state
must be depends on how the distance is measured.

In trace distance, the dimension enters polynomially. Christandl, K\"onig, Mitchison and
Renner~\cite{CKMR07} showed that the $k$-system marginal of an exchangeable state on
$(\mathbb C^d)^{\otimes N}$ is within $O(d^2k/N)$ of a mixture of product states.
Jeronimo, Wu and Xu~\cite{JeronimoWuXu26} recently improved this to $O(dk/N)$. Such bounds are
useful only when $N$ exceeds the dimension, and a dependence of this kind is necessary.
The antisymmetric state on $\mathbb C^d\otimes\mathbb C^d$, which is the normalized projection onto
the antisymmetric subspace, is $(d-1)$-extendible and yet has trace distance at least $1/2$ from
every separable state. Symmetric extensions therefore do not rule out entanglement. What they
constrain is how it can be detected: the antisymmetric state is a data-hiding
state~\cite{DLT02,EW02}, which two parties restricted to local operations and classical
communication (LOCC) can distinguish from a separable state only with advantage $O(1/d)$.

Brand\~ao, Christandl and Yard~\cite{BCY11} proved that, for measurements with one-way
communication, this is a general phenomenon: for every $N$-extendible state $\rho_{AB}$ there is a separable state
$\sigma_{AB}$ such that
\begin{equation}\label{eq:bcy}
 \norm{\rho_{AB}-\sigma_{AB}}_{\LOCCone}\ \le\ O\biggl(\sqrt{\frac{\log d_A}{N}}\biggr),
\end{equation}
where $d_A$ is the dimension of $A$ and
$\norm{\cdot}_{\LOCCone}$ is the \emph{one-way LOCC norm}, which measures distinguishability by
protocols with communication from $A$ to $B$ only~\cite[Corollary~2]{BCY11}. The bound is
logarithmic in $d_A$ and does not depend on the dimension of $B$. Brand\~ao and
Harrow~\cite{BrandaoHarrow17} gave information-theoretic proofs based on the chain rule for mutual
information and proved multipartite versions, and Li and Smith~\cite{LiSmith15} extended these to
fully one-way LOCC measurements, in which the systems are measured one at a time and each outcome
is passed to the systems not yet measured.

Bounds that are logarithmic in the dimension are also what the applications in theoretical computer
science need, since there the dimension is exponential in the number of qubits. Testing
$N$-extendibility is a semidefinite program, and these programs constitute the hierarchy of
Doherty, Parrilo and Spedalieri~\cite{DPS04} for the separability problem. Thus~\eqref{eq:bcy} gives
a quasipolynomial-time algorithm for weak membership in the set of separable states at constant
accuracy in the one-way LOCC norm~\cite[Corollary~3]{BCY11}. Similarly, a
verifier who expects a product state from two provers can instead ask a single prover for a state
on $AB_1\cdots B_N$, and~\eqref{eq:bcy} gives the equality $\QMA^{\LOCCone}(k)=\QMA$ for
$k=O(1)$~\cite[Corollary~4]{BCY11}: a constant number of unentangled proofs do not help a verifier
restricted to one-way LOCC.

All of these results require the communication to be one-way: each system is measured once, in
some order, and is never measured again. Whether this restriction can be removed has been asked
several times. Brand\~ao, Christandl and Yard~\cite[footnote~3 of the arXiv version]{BCY11}
ask whether their lower bound on $I(A:B\mid E)$ in terms of the one-way LOCC distance of
$\rho_{AB}$ from the separable states holds in the full LOCC norm for every state $\rho_{ABE}$.
Such a bound would imply~\eqref{eq:bcy} for two-way LOCC.
Li and Smith ask whether their theorem can be extended to
two-way LOCC or even to separable measurements~\cite{LiSmith15}. Tomer and
Zhandry~\cite{TomerZhandry25} conjecture a de Finetti theorem for general LOCC measurements in their
work on the cryptographic foundations of interactive quantum advantage.
By analogy with the fully one-way measurements of Li and Smith, we call an LOCC measurement
\emph{fully interactive}, or \emph{full} for short, when no restriction is placed on the order of the parties' turns or on
their number: every party may keep quantum memory and may act any number of times, depending on all
the messages received so far.
\begin{quote}
\emph{Is there a quantum de Finetti theorem with a logarithmic dependence on the local dimension
for fully interactive LOCC measurements?}
\end{quote}
The difficulty is that the known proofs measure the systems in sequence and condition on the
outcomes, whereas an interactive protocol may return to the same system many times. In this paper
we answer the question affirmatively, and not only for LOCC: the same bounds hold for all separable
measurements and, more generally, for all measurements whose effects have positive partial
transpose.

\subsection{Our results}

Throughout the paper, all Hilbert spaces are finite dimensional, and $d_A$ and $d_B$ denote the
dimensions of $A$ and of $B$. The \emph{LOCC norm} of the difference of two states $\rho$ and
$\sigma$ is
\[
 \norm{\rho-\sigma}_{\LOCC}=\sup_{\M}\,\norm{\M(\rho)-\M(\sigma)}_1 ,
\]
where the supremum is taken over all fully interactive LOCC measurements $\M$, and $\M(\rho)$
denotes the distribution of the outcome of $\M$ on $\rho$; the formal definitions are given in
Section~\ref{sec:locc}. Our first result is the bound~\eqref{eq:bcy} with the LOCC norm in place of
the one-way LOCC norm.

\begin{theorem}[Extendible states]\label{thm:bipartite}
Let $\rho_{AB}$ be an $N$-extendible state. There is a separable state $\sigma_{AB}$, with the same
marginals on $A$ and on $B$ as $\rho_{AB}$, such that
\[
 \norm{\rho_{AB}-\sigma_{AB}}_{\LOCC}\ \le\ O\biggl(\sqrt{\frac{\log d_A}{N}}\biggr).
\]
\end{theorem}

Theorem~\ref{thm:bipartite} is the fully interactive analogue of Corollary~2 of
Brand\~ao, Christandl and Yard~\cite{BCY11}. For two parties, fully interactive LOCC is usually
called two-way LOCC. The bound is independent of the number of rounds and of the dimension of $B$.

Theorem~\ref{thm:bipartite} is the simplest case of a de Finetti theorem for several systems. Let
$B_1,\dots,B_N$ be copies of the system $B$ and write $B^k=B_1\cdots B_k$. A state $\rho$ on $AB^N$ is \emph{exchangeable on the $B$
systems} if it is invariant under
every permutation of $B_1,\dots,B_N$. We do not require $\rho$ to be pure or to be supported on the
symmetric subspace. For such a state, $\rho_{AB^k}$ is the marginal on $A$ and any $k$ of the $B$
systems, and $\rho_B$ is the marginal on a single $B$ system. The LOCC norm of states on $AB^k$ is
taken with parties $A,B_1,\dots,B_k$. A finite
\emph{ensemble} $(p_i,\sigma_i^A,\sigma_i^B)$ of states on $A$ and on $B$ consists of a probability
distribution $(p_i)$ on a finite set together with states $\sigma_i^A$ on $A$ and $\sigma_i^B$ on
$B$.

\begin{theorem}[De Finetti theorem for fully interactive LOCC]\label{thm:main}
Let $\rho$ be a state on $AB^N$ that is exchangeable on the $B$ systems. There is a
finite ensemble $(p_i,\sigma_i^A,\sigma_i^B)$ of states on $A$ and on $B$, with
$\sum_ip_i\sigma_i^A=\rho_A$ and $\sum_ip_i\sigma_i^B=\rho_B$, such that, simultaneously for all
$1\le k\le N$,
\begin{equation}\label{eq:main}
 \Bigl\lVert\rho_{AB^k}-\sum_ip_i\,\sigma_i^A\otimes(\sigma_i^B)^{\otimes k}\Bigr\rVert_{\LOCC}
 \ \le\ O\biggl(\sqrt{\frac{k\,\log\bigl(d_A\,d_B^{\,k-1}\bigr)}{N}}\biggr).
\end{equation}
\end{theorem}

Thus a single mixture of product states approximates all the marginals $\rho_{AB^k}$ at once: the
ensemble depends neither on $k$ nor on the measurement, and its averages reproduce $\rho_A$ and
$\rho_B$ exactly. The proof gives a slightly stronger
bound, in which $\log(d_Ad_B^{k-1})$ is replaced by
\begin{equation}\label{eq:Hk}
 H_k=S(A)+(k-1)S(B),
\end{equation}
where $S(A)$ and $S(B)$ denote the von Neumann entropies, in nats, of $\rho_A$ and of $\rho_B$.

Theorem~\ref{thm:bipartite} is the case $k=1$: if $\rho$ is an extension of
$\rho_{AB}$ to $AB^N$ that is exchangeable on the $B$ systems, then the state
$\sigma_{AB}=\sum_ip_i\,\sigma_i^A\otimes\sigma_i^B$ is separable and its marginals are $\rho_A$
and $\rho_B$. At the other
extreme, when $A$ is trivial, Theorem~\ref{thm:main} states that the $k$-system marginal of an
exchangeable state is within LOCC distance $O(k\sqrt{\log d_B/N})$ of a mixture of product
states $\sigma^{\otimes k}$. This answers the question of Li and Smith for two-way LOCC. It also
proves the conjecture of Tomer and Zhandry, so that their result on proofs of quantumness with a
constant number of rounds holds unconditionally; see Section~\ref{sec:app}.

The question of Li and Smith also concerns separable measurements, whose effects are sums of
tensor products of positive semidefinite operators. Every LOCC measurement is separable, and every
separable measurement has positive partial transpose (PPT): all its effects remain positive
semidefinite under transposition on any subset of the parties. We write $\norm{\cdot}_{\SEP}$ and
$\norm{\cdot}_{\PPT}$ for the norms defined like the LOCC norm with these two classes of
measurements, so that
$\norm{\cdot}_{\LOCC}\le\norm{\cdot}_{\SEP}\le\norm{\cdot}_{\PPT}$.

\begin{theorem}[Separable and PPT measurements]\label{thm:intro-ppt}
Let $\rho$ be a state on $AB^N$ that is exchangeable on the $B$ systems. There is a
finite ensemble $(p_i,\sigma_i^A,\sigma_i^B)$ of states on $A$ and on $B$, with
$\sum_ip_i\sigma_i^A=\rho_A$ and $\sum_ip_i\sigma_i^B=\rho_B$, such that, simultaneously for all
$1\le k\le N$,
\begin{equation}\label{eq:intro-ppt}
 \Bigl\lVert\rho_{AB^k}-\sum_ip_i\,\sigma_i^A\otimes(\sigma_i^B)^{\otimes k}\Bigr\rVert_{\PPT}
 \ \le\ O\biggl(\sqrt{\frac{k\,\log\bigl(d_A\,d_B^{\,k-1}\bigr)}{N}}\biggr).
\end{equation}
In particular, Theorem~\ref{thm:bipartite} holds with the PPT norm in place of the LOCC norm, and
both statements hold for the SEP norm.
\end{theorem}

Theorem~\ref{thm:intro-ppt} is proved in Section~\ref{sec:ppt}, and it answers the rest of the
question of Li and Smith. In particular, for every $N$-extendible state there is a single
separable state such that the outcome distributions of every PPT measurement on the two states
are within $O(\sqrt{\log d_A/N})$ in $\ell_1$ distance.
As Table~\ref{tab:compare} shows, our bounds match the one-way results. For a marginal on $k$ of
$N$ systems of dimension $d$, $N=O(k^2\log d)$ suffices for constant error. Under the exponential
time hypothesis, the argument of Brand\~ao and Harrow~\cite{BrandaoHarrow17} rules out reducing
the exponent of $k$ from $2$ to $2-\delta$ for any constant $\delta>0$ at sufficiently small
constant error.

\begin{table}[t]
\centering
\renewcommand{\arraystretch}{1.5}
\begin{tabular}{@{}llll@{}}
\toprule
Reference & Measurements & Marginal & Error\\
\midrule
\cite{CKMR07} & all & $k$ of $N$ systems & $O\bigl(d^2k/N\bigr)$\\
\cite{JeronimoWuXu26} & all & $k$ of $N$ systems & $O\bigl(dk/N\bigr)$\\
\cite{BCY11,BrandaoHarrow17} & one-way LOCC & $AB$ of $AB^N$ & $O\bigl(\sqrt{\log d_A/N}\bigr)$\\
\cite{BrandaoHarrow17} & partially one-way LOCC & $k$ of $N$ systems & $O\bigl(\sqrt{k^2\log d/(N-k)}\bigr)$\\
\cite{LiSmith15} & fully one-way LOCC & $k$ of $N$ systems & $O\bigl(\sqrt{k^2\log d/(N-k)}\bigr)$\\
This work & LOCC, SEP, PPT & $AB^k$ of $AB^N$ & $O\bigl(\sqrt{k\log(d_Ad_B^{k-1})/N}\bigr)$\\
\bottomrule
\end{tabular}
\caption{Finite quantum de Finetti theorems. Each row bounds the distance between a marginal of an
exchangeable state and a mixture of product states, as measured by the
stated class of measurements; $d$ denotes the dimension of a single system. The bounds
of~\cite{CKMR07,JeronimoWuXu26} are in trace distance. The entry for~\cite{LiSmith15} follows from
their bound $(k-1)^2\log d/(N-k)$ on the relative entropy of the outcome distributions through
Pinsker's inequality.}
\label{tab:compare}
\end{table}

Our last de Finetti theorem concerns a joint extension of $\rho_{AB}$ to $A^MB^N$. Let
$A_1,\dots,A_M$ be copies of $A$ and write $A^\ell=A_1\cdots A_\ell$. We call a state on
$A^MB^N$ \emph{separately exchangeable} if it is invariant under permutations of the $A$
systems and, independently, under permutations of the $B$ systems. Thus one state on $A^MB^N$
extends $\rho_{AB}$ on both sides, with marginal $\rho_{AB}$ on every pair $A_iB_j$.

\begin{theorem}[Two-sided de Finetti theorem]\label{thm:intro-two}
Let $\rho$ be a separately exchangeable state on $A^MB^N$.
There is a finite ensemble $(p_i,\sigma_i^A,\sigma_i^B)$ of states on $A$ and on $B$, with
$\sum_ip_i\sigma_i^A=\rho_A$ and $\sum_ip_i\sigma_i^B=\rho_B$, such that, simultaneously for all
$1\le \ell\le M$ and $1\le k\le N$,
\begin{multline}\label{eq:intro-two}
 \Bigl\lVert\rho_{A^\ell B^k}-\sum_ip_i\,(\sigma_i^A)^{\otimes \ell}\otimes(\sigma_i^B)^{\otimes k}\Bigr\rVert_{\PPT}\\
 \le\ O\biggl(\sqrt{\frac{\ell(\ell-1)\log d_A}{M}+\frac{k(k-1)\log d_B}{N}
 +\frac{\ell k\,\min\{M\log d_A,\,N\log d_B\}}{MN}}\biggr).
\end{multline}
\end{theorem}

The three terms account for the pairs of $A$ systems, the pairs of $B$ systems, and the pairs that
consist of one system of each kind. The bound of Theorem~\ref{thm:main} has the same form: there
are $k$ pairs $(A,B_j)$, which contribute $k\log d_A/N$, and $k(k-1)$ pairs of $B$ systems, which
contribute $k(k-1)\log d_B/N$. For $\ell=k=1$ only the last term remains, and it is the better of the
two bounds that Theorem~\ref{thm:intro-ppt} gives from either extension alone. The proof gives a
stronger bound, in which $\min\{M\log d_A,\,N\log d_B\}$ is replaced by a mutual information in
$\rho$ between some of the systems on one side and all the other systems, so that this correlation
is shared among the $MN$ pairs $(A_i,B_j)$; the precise statement is
Theorem~\ref{thm:two-sided} in Appendix~\ref{sec:two-sided}.

The LOCC de Finetti theorem has an immediate application to quantum proofs. For a class
$\mathsf C\in\{\LOCC,\SEP,\PPT\}$ of measurements, let $\QMA^{\mathsf C}(k)$ denote the class of
problems that have a proof system with $k$ unentangled quantum proofs in which the two-outcome
measurement that the verifier performs on the proofs, with the proofs as the parties, is in
$\mathsf C$.

\begin{corollary}[Unentangled proofs]\label{cor:intro-qma}
For every polynomially bounded $k\ge2$,
\[
 \QMA^{\LOCC}(k)=\QMA^{\SEP}(k)=\QMA^{\PPT}(k)=\QMA .
\]
\end{corollary}

For $\SEP$ and $\PPT$ the condition applies to both the accepting and the rejecting
effect of the verifier. Harrow and Montanaro~\cite{HM13} showed that the one-sided separability
condition, on the accepting effect alone, does not restrict the power of $\QMA(2)$, so
Corollary~\ref{cor:intro-qma} does not extend to it unless $\QMA(2)=\QMA$.

\subsection{Technical overview}\label{sec:overview}

The information-theoretic proofs of~\cite{BCY11,BrandaoHarrow17,LiSmith15} follow a common template,
which originates in the classical setting. By the chain rule and the bound $I(A:B^r)\le 2S(A)$,
\[
 \sum_{\ell=0}^{r-1} I(A:B_{\ell+1}\mid B^\ell)=I(A:B^r)\le 2S(A)
\]
for every $r\le N$. Hence, if $\ell$ is chosen uniformly at random, then the system $B_{\ell+1}$ is
on average nearly independent of $A$ conditioned on the prefix $B^\ell$. If the prefix were a
classical register, then conditioning on its value would produce a mixture of product states, at a
cost controlled by $I(A:B_{\ell+1}\mid B^\ell)$ through Pinsker's inequality. In a one-way protocol
the prefix can be measured first, which makes it classical. In an interactive protocol no such
ordering exists, and measuring a quantum conditioning system may increase the conditional mutual
information.

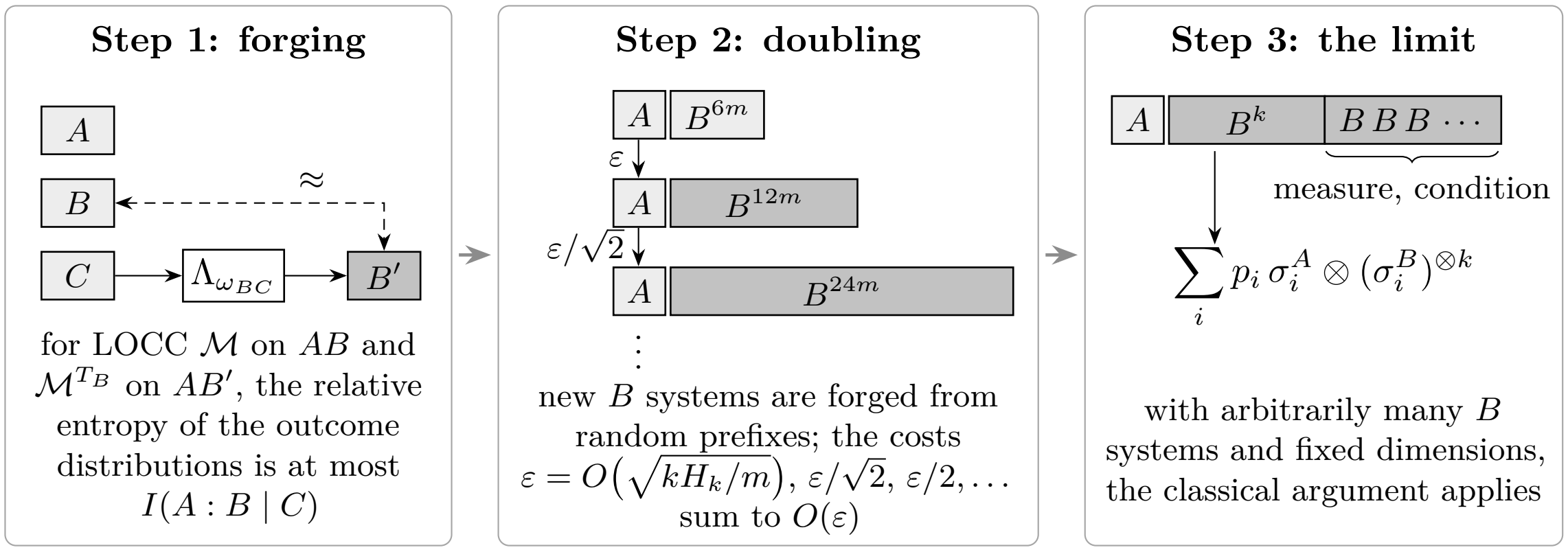
\begin{figure}[t]
\centering
\begin{tikzpicture}[>=Stealth, font=\small,
  sys/.style={draw, line width=.5pt, minimum height=4.6mm, inner sep=0pt, fill=black!7, font=\footnotesize},
  forged/.style={sys, fill=black!24},
  op/.style={draw, line width=.5pt, minimum height=5mm, minimum width=7mm, inner sep=2pt, fill=white},
  note/.style={font=\footnotesize, align=flush center},
  panel/.style={draw=black!35, rounded corners=3pt},
  ttl/.style={font=\small\bfseries}]
\begin{scope}
  \draw[panel] (-0.25,-2.95) rectangle (4.05,2.25);
  \node[ttl] at (1.9,1.9) {Step 1: forging};
  \node[sys, minimum width=7mm] (A1) at (0.45,1.05) {$A$};
  \node[sys, minimum width=7mm] (B1) at (0.45,0.35) {$B$};
  \node[sys, minimum width=7mm] (C1) at (0.45,-0.35) {$C$};
  \node[op] (L) at (1.95,-0.35) {$\Lambda_{\omega_{BC}}$};
  \node[forged, minimum width=7mm] (Bt) at (3.4,-0.35) {$B'$};
  \draw[->] (C1) -- (L);
  \draw[->] (L) -- (Bt);
  \draw[<->, densely dashed] (B1.east) -- ++(1.2,0) -| node[pos=0.25, above, font=\footnotesize] {$\approx$} (Bt.north);
  \node[note, text width=3.9cm] at (1.9,-1.82) {for LOCC $\M$ on $AB$ and $\M^{T_B}$ on $AB'$, the relative entropy of the outcome distributions is at most $I(A:B\mid C)$};
\end{scope}
\begin{scope}[shift={(4.75,0)}]
  \draw[panel] (-0.25,-2.95) rectangle (4.95,2.25);
  \node[ttl] at (2.35,1.9) {Step 2: doubling};
  \foreach \y/\w/\lab/\st in {1.2/0.9/{B^{6m}}/sys, 0.35/1.8/{B^{12m}}/forged, -0.5/3.3/{B^{24m}}/forged}{
    \node[sys, minimum width=5mm, anchor=west] at (0.85,\y) {$A$};
    \node[\st, minimum width=\w cm, anchor=west] at (1.4,\y) {$\lab$};
  }
  \draw[->] (1.1,0.96) -- node[left, font=\footnotesize] {$\varepsilon$} (1.1,0.59);
  \draw[->] (1.1,0.11) -- node[left, font=\footnotesize] {$\varepsilon/\sqrt2$} (1.1,-0.26);
  \node[font=\footnotesize] at (1.1,-0.98) {$\vdots$};
  \node[note, text width=4.8cm] at (2.35,-2.12) {new $B$ systems are forged from random prefixes; the costs $\varepsilon=O\bigl(\sqrt{kH_k/m}\bigr)$, $\varepsilon/\sqrt2$, $\varepsilon/2,\dots$ sum to $O(\varepsilon)$};
\end{scope}
\begin{scope}[shift={(10.4,0)}]
  \draw[panel] (-0.25,-2.95) rectangle (4.35,2.25);
  \node[ttl] at (2.05,1.9) {Step 3: the limit};
  \node[sys, minimum width=5mm, anchor=west] at (0,1.15) {$A$};
  \node[forged, minimum width=1.5cm, anchor=west] at (0.55,1.15) {$B^{k}$};
  \node[forged, minimum width=1.7cm, anchor=west] at (2.05,1.15) {$B\,B\,B\,\cdots$};
  \draw[decorate, decoration={brace, mirror, amplitude=3pt}] (2.07,0.85) -- (3.73,0.85)
     node[midway, below=3pt, font=\footnotesize] {measure, condition};
  \draw[->] (1.0,0.85) -- (1.0,-0.05);
  \node at (2.05,-0.45) {$\displaystyle\sum_i p_i\,\sigma_i^A\otimes(\sigma_i^B)^{\otimes k}$};
  \node[note, text width=4.2cm] at (2.05,-2.05) {with arbitrarily many $B$ systems and fixed dimensions, the classical argument applies};
\end{scope}
\draw[->, line width=0.9pt, black!45] (4.12,-0.15) -- (4.43,-0.15);
\draw[->, line width=0.9pt, black!45] (9.77,-0.15) -- (10.08,-0.15);
\end{tikzpicture}
\caption{The three steps of the proof of Theorem~\ref{thm:main}. In Step~1, the forging lemma
replaces $B$ by the output $B'$ of a channel acting on $C$. In Step~2, forging doubles the number of
$B$ systems; shaded systems are forged, and each doubling costs less than the previous one. In
Step~3, the additional $B$ systems are measured, and conditioning on the outcomes gives the mixture
of product states.}
\label{fig:roadmap}
\end{figure}

Our proof avoids measuring the prefix. It consists of three steps, which
Figure~\ref{fig:roadmap} summarizes.

\paragraph{Step 1: forging.}
Consider first a classical distribution $p(a,b,c)$. A party who holds $c$ but not $a$ can sample a
substitute $b'$ from the conditional distribution $p(\,\cdot\mid c)$. We call the resulting
distribution $p(a,c)\,p(b'\mid c)$ a \emph{forgery} of $p$, and its quality is measured exactly by
the conditional mutual information:
\[
 D\bigl(p(a,b,c)\,\big\|\,p(a,c)\,p(b\mid c)\bigr)=I(A:B\mid C).
\]
For a quantum state $\omega_{ABC}$ we define in Section~\ref{sec:fchannel} a \emph{forging channel}
$\Lambda_{\omega_{BC}}$ from $C$ to $B$, which is built from $\omega_{BC}$ alone and which, for a
classical state, samples from $p(\,\cdot\mid c)$. It produces the \emph{forged state}
$\tilde\omega_{AB}=(\id_A\otimes\Lambda_{\omega_{BC}})(\omega_{AC})$.
Lemma~\ref{lem:forging}, the forging lemma, states that for every LOCC measurement $\M$ between $A$
and $B$,
\begin{equation}\label{eq:overview-lemma}
 D\bigl(\M(\omega_{AB})\,\big\|\,\M^{T_B}(\tilde\omega_{AB})\bigr)\ \le\ I(A:B\mid C)_\omega .
\end{equation}
Here $\M^{T_B}$ denotes the measurement obtained from $\M$ by transposing its effects on $B$. The
transposition is the new feature of the quantum case. The forging channel contains a transpose,
without which it would not be completely positive in general, and this transpose is compensated by
transposing the measurement on $B$. This is harmless for LOCC, because the partial transpose of an
LOCC measurement is again an LOCC measurement (Fact~\ref{lem:merge}), whereas the partial
transpose of a state need not be positive. The inequality~\eqref{eq:overview-lemma} is close to the
recoverability theorems of Fawzi and Renner~\cite{FR15}, of Junge, Renner, Sutter, Wilde and
Winter~\cite{JRSWW18} and of Sutter, Berta and Tomamichel~\cite{SBT17}, which reconstruct
$\omega_{ABC}$ from $\omega_{AC}$ by a channel acting on $C$ alone, up to an error controlled by
$I(A:B\mid C)$. Their recovery map gives a substitute for $B$ that is valid for all measurements,
with no transposition. The forging channel divides by $\omega_C$ in the same way. For fixed
$\omega_C$, its formula is linear in $\omega_{BC}$, and tracing out some of the outputs simply
replaces $\omega_{BC}$ by the corresponding marginal. Thus forging a list of systems and discarding
some of them is the same as forging the others. The doubling step below needs this property,
and the transposition and the restriction on the measurements are its price.
Remark~\ref{rem:recover} gives the comparison.

The proof of~\eqref{eq:overview-lemma} is a potential argument on the protocol tree. In the
classical case, for a node $h$ of the tree, write
$\Pr[a,b,c,h]$ for the probability that the inputs are $(a,b,c)$ and the protocol reaches
$h$, and define the potential
\[
 \F_h=\sum_{a,b,c}\Pr[a,b,c,h]\,\log\frac{p(a,b,c)\,p(c)}{p(a,c)\,p(b,c)} .
\]
Then $\F_h=I(A:B\mid C)$ at the root, $\F_h$ is the sum of the potentials of the children of $h$,
and at a leaf the log-sum inequality gives $\F_h\ge p_h\log(p_h/q_h)$,
where $p_h$ and $q_h$ are the probabilities of reaching $h$ under $p$ and under its forgery.
Summing over the leaves bounds the relative entropy of the outcome distributions by
$I(A:B\mid C)$. This is the chain rule for relative entropy along the transcript, familiar from
information complexity~\cite{CSWY01,BBCR13}. It rests on the rectangle
property~\cite{BYJKS04}: the probability of reaching $h$ given $(a,b)$ factors into Alice's part
and Bob's part, and these factors cancel in the likelihood ratio. In the quantum setting the potential is built from the unnormalized states that the
operations along the path to $h$ produce, and additivity becomes monotonicity. Since the potential
never increases, the bound does not degrade with the number of rounds.

\paragraph{Step 2: doubling.}
The forged state $\tilde\omega_{AB}$ need not be separable, so a single
application of the forging lemma does not yield a separable state. Instead, we use forging to
increase the number of $B$ systems. Let $\rho$ be a state on $AB^{6m}$ that is exchangeable
on the $B$ systems, choose $\ell$ uniformly from $\{0,\dots,m-1\}$, and forge a substitute for
$B_{\ell+1}$ from the prefix $B^\ell$. Consider an LOCC measurement between $A$ and a single $B$
system. By the forging lemma, Pinsker's inequality and the chain rule, its outcome distribution on
$A$ and $B_{\ell+1}$ and the outcome distribution of the transposed measurement on $A$ and the
substitute are at $\ell_1$ distance at most $\sqrt{2\,I(A:B_{\ell+1}\mid B^\ell)}$, and on average
over $\ell$,
\[
 \Exp_\ell\sqrt{2\,I(A:B_{\ell+1}\mid B^\ell)}\ \le\ \sqrt{\frac{4S(A)}{m}} .
\]
A forging channel may forge many systems at once, and
it is compatible with marginals: discarding some of its outputs gives the forging channel built
from the corresponding marginal (Proposition~\ref{prop:channel}). We can therefore forge long lists
of systems and analyze a few of them at a time. We partition the $B$
systems into three groups of $2m$ systems and apply, within each
group, a forging channel to a prefix of random length.
The result is a state on $AB^{12m}$, exchangeable on the $B$ systems, whose $k$-system marginals are
within LOCC distance $O(\sqrt{kH_k/m})$ of those of the original state, up to a partial
transposition of the measurement that cancels after two iterations. Here $H_k$ is the
quantity~\eqref{eq:Hk}; it takes the place of $S(A)$ because, in a hybrid argument over the $k$
systems, the systems that are not being replaced are treated as part of $A$. Each iteration
doubles $m$, so the costs form a geometric series whose sum
is again $O(\sqrt{kH_k/m})$.

\paragraph{Step 3: the limit.}
Iterating indefinitely, we obtain extensions with arbitrarily many $B$ systems, while the
dimensions stay fixed. With that many systems, a de Finetti theorem in trace norm applies,
Proposition~\ref{prop:limit}: its error depends on the dimensions, but it tends to zero as the
number of systems grows. The dimensions therefore do not enter~\eqref{eq:main} through this step.

\paragraph{Separable and PPT measurements.}
A separable or PPT measurement need not admit an LOCC protocol tree, so the potential argument
does not apply in general.
Instead we write the conditional mutual information as a difference of two relative entropies,
express each of them as an integral of quadratic minimization problems, and insert a candidate
built from the effects of the measurement. Positivity of the effects controls one of the two
quadratic terms and positivity of their partial transposes controls the other. This gives the
forging lemma for PPT measurements with the same forging channel, and the rest of the proof of
Theorem~\ref{thm:main} applies unchanged.

\paragraph{Two-sided extensions.}
Given a separately exchangeable joint extension on $A^M B^N$, we can apply the chain rule
twice, so that forging one $A$ system from a prefix $A^aB^b$ of random lengths $a<p$ and $b<q$
costs $I(A^p:B^q)/(pq)$ on average. This is the source of the product $MN$ in~\eqref{eq:intro-two}. The doubling step forges a
longer list of $A$ systems from such prefixes at the expense of a few $B$ systems, and at
least half of the $B$ systems remain throughout.

\paragraph{Organization of the paper.}
Section~\ref{sec:prelim} collects the preliminaries: entropy inequalities, relative entropy, LOCC
measurements and their partial transposes, and
informationally complete measurements. Section~\ref{sec:fchannel} defines the forging channel, and
Section~\ref{sec:forging} proves the forging lemma for LOCC measurements. Section~\ref{sec:definetti} proves Theorem~\ref{thm:main}. Section~\ref{sec:ppt} extends the
forging lemma and Theorem~\ref{thm:main} to separable measurements and to measurements with positive
partial transpose. Section~\ref{sec:app} contains the applications.
Appendix~\ref{sec:two-sided} proves the de Finetti theorem for states with a
separately exchangeable joint extension.

\section{Preliminaries}\label{sec:prelim}

\subsection{Notation}
All Hilbert spaces are finite dimensional. A state is a positive semidefinite operator of trace one.
Subscripts denote marginals obtained by partial trace, and identity factors are often suppressed.
For a list of systems we write $B^k=B_1\cdots B_k$, with $B^0$ trivial. The dimensions of $A$
and of each $B$ system are $d_A$ and $d_B$. We fix a product basis on
every tensor product; the transpose $Z^T$ and the partial transpose $Z^{T_B}$ on a system $B$ are
taken in these bases. The trace norm is $\norm{Z}_1=\Tr\sqrt{Z^*Z}$, and $\log$ is the natural
logarithm. A \emph{channel} is a completely positive, trace-preserving linear map.

\subsection{Entropy and relative entropy}

We write $S(U)=-\Tr\rho_U\log\rho_U$ for the von Neumann entropy of the marginal on $U$ of a state
$\rho$. The conditional entropy, the mutual information and the conditional mutual information are
\begin{gather*}
 S(U\mid V)=S(UV)-S(V),\qquad I(U:V)=S(U)+S(V)-S(UV),\\
 I(U:V\mid W)=S(UW)+S(VW)-S(UVW)-S(W).
\end{gather*}
When the state is not clear from the context, we indicate it
by a subscript, as in $I(U:V\mid W)_\rho$.
Strong subadditivity states that $I(U:V\mid W)\ge 0$~\cite[Theorem~5.36]{Watrous18}. Consecutive
terms telescope, which gives the chain rule
\[
 I(U:V_1\cdots V_r)=\sum_{\ell=0}^{r-1}I(U:V_{\ell+1}\mid V^\ell).
\]

\begin{fact}[Information budget]\label{lem:budget}
For every state on $UV$ and every state on $UV_1\cdots V_r$,
\[
 I(U:V)\le 2S(U)\qquad\text{and}\qquad\sum_{\ell=0}^{r-1}I(U:V_{\ell+1}\mid V^\ell)\le 2S(U).
\]
\end{fact}

The first inequality is the Araki--Lieb inequality $S(UV)\ge S(V)-S(U)$~\cite{AL70}, and the
second follows from the first by the chain rule.

We also use the relative entropy. For positive semidefinite operators $X,Y$ of arbitrary trace, let
\[
 D(X\|Y)=\begin{cases}
 \Tr X(\log X-\log Y) & \text{if }\supp X\subseteq\supp Y,\\[.5ex]
 +\infty & \text{otherwise,}
 \end{cases}
\]
with the logarithms taken on the supports and $D(0\|Y)=0$. For probability vectors this is the
Kullback--Leibler divergence. We use the following facts.

\begin{lemma}[Properties of relative entropy]\label{lem:relent}
Let $X,Y$ be positive semidefinite.
\begin{enumerate}
\item (Data processing) $D(\Phi(X)\|\Phi(Y))\le D(X\|Y)$ for every channel $\Phi$.
\item (Scaling) $D(a\rho\|b\sigma)=aD(\rho\|\sigma)+a\log(a/b)$ for states $\rho,\sigma$ and $a,b>0$; in
particular $D(uX\|uY)=uD(X\|Y)$ for $u>0$.
\item (Direct sum) $D\bigl(\bigoplus_xX_x\,\big\|\,\bigoplus_xY_x\bigr)=\sum_xD(X_x\|Y_x)$ for
block-diagonal operators with a classical label $x$.
\item (Pinsker) $D(\rho\|\sigma)\ge\frac12\norm{\rho-\sigma}_1^2$ for states $\rho,\sigma$.
\end{enumerate}
\end{lemma}

Items 1 and 4 are standard~\cite[Theorems~5.35 and~5.38]{Watrous18}, and items 2 and 3 follow
directly from the definition. Forgetting the label in item 3, that is, adding the
blocks, is a channel, so by item 1 it can only decrease the relative entropy.

The mutual information is a relative entropy, $I(U:V)=D(\rho_{UV}\|\rho_U\otimes\rho_V)$,
and conditioning on a classical system averages it.

\begin{lemma}[Classical conditioning]\label{lem:record}
Let $\rho_{UVW}=\sum_wp_w\,\rho^w_{UV}\otimes|w\rangle\langle w|$ be a state that is classical on
$W$. Then
\[
 I(U:V\mid W)_\rho=\sum_wp_w\,D\bigl(\rho^w_{UV}\,\big\|\,\rho^w_U\otimes\rho^w_V\bigr).
\]
\end{lemma}

This follows from the identity $S(XW)=H(p)+\sum_wp_wS(X)_{\rho^w}$ for a classical register $W$,
where $H$ is the Shannon entropy.

\subsection{LOCC measurements}\label{sec:locc}

Consider parties $P_0,\dots,P_k$, each holding one of the input systems together with private
quantum memory. An \emph{instrument} is a family $(\cE_x)_x$ of completely positive maps whose sum is
a channel; branch $x$ occurs with probability $\Tr\cE_x(\rho)$ on input $\rho$.

\begin{definition}
A (finite) \emph{LOCC protocol} is a finite rooted tree. At each internal node $h$, one party,
determined by the history $h$, applies an instrument, also determined by $h$, to its own registers,
and the children of $h$ correspond to the outcomes of that instrument. The outcome is broadcast as a
classical message. Leaves are labelled by reported outcomes $z$; several leaves may carry the same
label. Shared randomness can be generated by one party and broadcast, so it is included.
The resulting measurement $\M$ assigns to a state $\rho$ the distribution $\M(\rho)$ of reported
outcomes. An \emph{LOCC measurement} is one arising this way.
\end{definition}

No restriction is placed on the order of the parties' turns or on their number, so these are the
fully interactive LOCC measurements of the introduction.

Along a path from the root to a node $h$ all choices are fixed, and operations of different parties
commute, so the maps applied along the path factorize into one completely positive map for each
party. Consequently a leaf $h$ is reached with probability
\[
 \Tr\bigl[\bigl(E^{(0)}_h\otimes\cdots\otimes E^{(k)}_h\bigr)\,\rho\bigr],
\]
where $E^{(j)}_h$ is a positive semidefinite
operator on the input system of $P_j$, and every LOCC measurement is a POVM whose effects are sums
of such product operators. Taking the supremum over finite
protocols in the definition of $\norm{\cdot}_{\LOCC}$ also covers limits of such POVMs, by continuity
of the $\ell_1$ distance of the outcome distributions. Since every measurement is a channel to a classical register,
$\norm{\rho-\sigma}_{\LOCC}\le\norm{\rho-\sigma}_1$.

\begin{fact}[Merging and transposing parties]\label{lem:merge}
Let $\M$ be an LOCC measurement with parties $P_0,\dots,P_k$.
\begin{enumerate}
\item For any partition of the parties into groups, $\M$ is an LOCC measurement whose parties are
the merged groups.
\item For any set $S$ of parties, let $\M^{T_S}$ be the POVM whose effects are the effects of $\M$
partially transposed on the input systems of the parties in $S$. Then $\M^{T_S}$ is an LOCC
measurement, with the same leaves and the leaf effects of the parties in $S$ replaced by their
transposes.
\end{enumerate}
\end{fact}

For item 2, every Kraus operator used by a party in $S$ is replaced by its entrywise complex
conjugate in the fixed bases.

\subsection{Informationally complete measurements}\label{sec:ic}
A finite POVM $(D_y)_y$ on $B$ is \emph{informationally complete} if its effects span the Hermitian
operators on $B$. Such POVMs exist~\cite{CavesFuchsSchack02}, and we fix one of them. The linear map
$Z\mapsto(\Tr[D_yZ])_y$ is then injective, so there are fixed operators $R_y$ on $B$ with
\[
 Z=\sum_y\Tr[D_yZ]\,R_y\qquad\text{for every operator $Z$ on $B$.}
\]
We write
\[
 \D(Z)=\sum_y\Tr[D_yZ]\,|y\rangle\langle y| ,\qquad c_B=\max_y\norm{R_y}_1
\]
for the measurement channel and for the constant that governs its inversion.

\begin{lemma}[Inverting an informationally complete measurement]\label{lem:ic}
For every operator $Z$ on $U\otimes B$,
\[
 \norm{Z}_1\ \le\ c_B\,\norm{(\id_U\otimes\D)(Z)}_1 .
\]
\end{lemma}

\begin{proof}
Applying the inversion formula on $B$ gives $Z=\sum_yZ_y\otimes R_y$ with
$Z_y=\Tr_B[(I_U\otimes D_y)Z]$. By the triangle inequality and
$\norm{X\otimes R}_1=\norm X_1\norm R_1$,
\[
 \norm Z_1\ \le\ \sum_y\norm{Z_y}_1\,\norm{R_y}_1\ \le\ c_B\sum_y\norm{Z_y}_1
 \ =\ c_B\,\Bigl\lVert\sum_yZ_y\otimes|y\rangle\langle y|\Bigr\rVert_1
 \ =\ c_B\,\norm{(\id_U\otimes\D)(Z)}_1 . \qedhere
\]
\end{proof}

\section{The forging channel}\label{sec:fchannel}

The forging channel is the central object of this paper. The classical forger of
Section~\ref{sec:overview} samples a substitute from $p(\,\cdot\mid c)$, that is, it divides the
joint distribution of $(b,c)$ by the distribution of $c$. For a quantum state $\omega_{ABC}$
there is no conditional distribution to sample from. The established counterpart is the rotated Petz
recovery map of Junge et al.~\cite{JRSWW18}, which acts on $C$ alone and is determined by
$\omega_{BC}$. The forging channel is a variant of it. It uses the derivative of the matrix
logarithm to divide by $\omega_C$ and, for fixed $\omega_C$, depends linearly on $\omega_{BC}$.
For every LOCC measurement $\M$, and more generally for every PPT measurement, the forging
lemmas of Sections~\ref{sec:forging} and~\ref{sec:ppt} compare $\M$ on the original state with
$\M^{T_B}$ on the forged state. The relative entropy between the two outcome distributions is at
most $I(A:B\mid C)$. For a single system this is weaker than what the recovery map gives, which
holds for all measurements and without a transpose~\cite{SBT17}. What the forging channel adds is
compatibility with marginals, on which all the de Finetti theorems of this paper rest.
Section~\ref{sec:forge-def} defines the channel, and
Sections~\ref{sec:dlog} and~\ref{sec:channel} establish the properties of the derivative of the
logarithm and of the channel.

\subsection{Definition}\label{sec:forge-def}

We begin with the map that divides by $\omega_C$. For an operator $\varphi>0$, put
$R_s=(\varphi+sI)^{-1}$ for $s\ge0$ and, for every operator $Z$ on the same space,
\begin{equation}\label{eq:Tdef}
 \T_\varphi(Z)=\int_0^\infty R_s\,Z\,R_s\,ds .
\end{equation}
We will show in Lemma~\ref{lem:dlog} that the map $\T_\varphi$ is completely positive and that
it is the derivative of the matrix logarithm at $\varphi$. When $Z$ commutes with $\varphi$, it is the division
$\T_\varphi(Z)=\varphi^{-1}Z$.

\begin{definition}[Forging channel]\label{def:forge}
Let $\omega_{ABC}$ be a state with $\omega_C>0$. The \emph{forging channel} built from
$\omega_{BC}$ is the map from operators on $C$ to operators on $B$
\[
 \Lambda_{\omega_{BC}}(Z)=\Bigl(\Tr_C\bigl[\omega_{BC}\,(I_B\otimes\T_{\omega_C}(Z))\bigr]\Bigr)^T .
\]
The \emph{forged state} is $\tilde\omega_{AB}=(\id_A\otimes\Lambda_{\omega_{BC}})(\omega_{AC})$.
\end{definition}

We will show in Proposition~\ref{prop:channel} that $\Lambda_{\omega_{BC}}$ is a channel, so
that the forged state is a state, and that when $\omega_{BC}$ is classical on $C$ the channel
reads $c$ and prepares the transpose of the conditional state of $B$ given $c$. For a classical
distribution this is the forger of Section~\ref{sec:overview}, which samples from
$p(\,\cdot\mid c)$. Throughout this section and the next we assume $\omega_C>0$. This loses no generality,
since $\omega_{ABC}$ is supported on $A\otimes B\otimes\supp\omega_C$, and we will extend the
channel to the original space $C$ in Section~\ref{sec:channel}.

The transpose in Definition~\ref{def:forge} is needed for complete positivity. For the maximally
entangled state of Proposition~\ref{prop:channel}(4), we will see that the forging channel is the
identity. The map without the transpose,
$Z\mapsto\Tr_C[\omega_{BC}(I_B\otimes\T_{\omega_C}(Z))]$, is then the transposition, which is
not completely positive.

\subsection{The derivative of the matrix logarithm}\label{sec:dlog}

The map $\T_\varphi$ of~\eqref{eq:Tdef} goes back to
Lieb~\cite{Lie73}, who identified it as the derivative of the matrix logarithm. Sutter, Berta
and Tomamichel~\cite[Lemma~3.4]{SBT17} showed that it is the average of the rotated divisions
$Z\mapsto\varphi^{-(1+it)/2}Z\varphi^{-(1-it)/2}$ over the density
$\beta_0(t)=\pi/(2(\cosh(\pi t)+1))$, which is how the rotated Petz map divides. We collect the
properties that we use and include their short proofs.

\begin{lemma}[Derivative of the matrix logarithm]\label{lem:dlog}
Let $\varphi>0$ be an operator on a $d$-dimensional space with eigenvalues $\lambda_1,\dots,\lambda_d$, and let
$\T_\varphi$ be the map~\eqref{eq:Tdef}, with $R_s=(\varphi+sI)^{-1}$. For Hermitian $Z$,
\begin{equation}\label{eq:Tderiv}
 \frac{d}{du}\log(\varphi+uZ)\Big|_{u=0}=\T_\varphi(Z) .
\end{equation}
In an eigenbasis of $\varphi$,
\[
 \T_\varphi(Z)_{ij}=\begin{cases}
 Z_{ij}\,\dfrac{\log \lambda_i-\log \lambda_j}{\lambda_i-\lambda_j} & \text{if }\lambda_i\ne \lambda_j,\\[2ex]
 Z_{ij}\,\dfrac1{\lambda_i} & \text{if }\lambda_i=\lambda_j.
 \end{cases}
\]
Moreover, the following hold.
\begin{enumerate}
\item $\T_\varphi$ is completely positive;
\item $\Tr[V\,\T_\varphi(Z)]=\Tr[\T_\varphi(V)\,Z]$ for all $V,Z$;
\item $\T_\varphi(\varphi)=I$, while $\T_\varphi(I)=\varphi^{-1}$ and $\Tr\T_\varphi(Z)=\Tr[\varphi^{-1}Z]$;
\item for $Y>0$ and Hermitian $Z$,
\[
 \frac{d}{du}\Tr\bigl[(Y+uZ)\log(Y+uZ)\bigr]\Big|_{u=0}=\Tr\bigl[(\log Y+I)\,Z\bigr];
\]
\item for every operator $W$ and Hermitian $Z$,
\[
 \frac{d}{du}\Tr\bigl[W\log(\varphi+uZ)\bigr]\Big|_{u=0}=\Tr\bigl[W\,\T_\varphi(Z)\bigr].
\]
\end{enumerate}
\end{lemma}

\begin{proof}
For $x>0$,
\[
 \int_0^R\Bigl(\frac1{1+s}-\frac1{x+s}\Bigr)ds=\log\frac{1+R}{x+R}+\log x\ \longrightarrow\ \log x
 \qquad\text{as }R\to\infty.
\]
Applied to the eigenvalues of $\varphi+uZ$, which is positive for small $|u|$,
\[
 \log(\varphi+uZ)=\int_0^\infty\Bigl(\frac1{1+s}\,I-(\varphi+uZ+sI)^{-1}\Bigr)ds .
\]
Let $\lambda_{\min}$ be the smallest eigenvalue of $\varphi$. For all sufficiently small
$|u|$ we have $\varphi+uZ\ge(\lambda_{\min}/2)I$. The derivative of the integrand is
$(\varphi+uZ+sI)^{-1}Z(\varphi+uZ+sI)^{-1}$, whose operator norm is bounded by
$\norm Z_\infty/(\lambda_{\min}/2+s)^2$ uniformly in such $u$, where $\norm Z_\infty$ is the operator norm of $Z$. This bound is integrable,
so we may differentiate under the integral at $u=0$, giving~\eqref{eq:Tderiv}. In an eigenbasis,
$(R_sZR_s)_{ij}=Z_{ij}/((\lambda_i+s)(\lambda_j+s))$, and the entrywise formula follows from
\[
 \int_0^\infty\frac{ds}{(\lambda_i+s)(\lambda_j+s)}=\frac{\log \lambda_i-\log \lambda_j}{\lambda_i-\lambda_j}\quad\text{for }\lambda_i\ne \lambda_j,
 \qquad
 \int_0^\infty\frac{ds}{(\lambda_i+s)^2}=\frac1{\lambda_i}.
\]

Item 1: each map $Z\mapsto R_sZR_s$ is completely positive, and so is an integral of such maps.
Item 2: $\Tr[VR_sZR_s]=\Tr[R_sVR_s\,Z]$ by cyclicity; integrate. Item 3: $\varphi$ commutes with $R_s$,
so $\T_\varphi(\varphi)=\varphi\int_0^\infty(\varphi+sI)^{-2}ds=I$; similarly $\T_\varphi(I)=\varphi^{-1}$,
and $\Tr\T_\varphi(Z)=\Tr[\T_\varphi(I)Z]$ by item 2. Item 5 is~\eqref{eq:Tderiv} paired with $W$.
Item 4: by the product rule and item 5 (with $\varphi=Y$, $W=Y$), the derivative is
$\Tr[Z\log Y]+\Tr[Y\,\T_Y(Z)]=\Tr[Z\log Y]+\Tr[\T_Y(Y)Z]=\Tr[(\log Y+I)Z]$, using items 2 and 3.
\end{proof}

\subsection{Properties of the forging channel}\label{sec:channel}

We prove that the forging channel is a channel and record the properties that we use later. The
sublist property is the compatibility with marginals that we will need in Section~\ref{sec:definetti}. For
fixed $\omega_C$, the formula for the forging channel is linear in $\omega_{BC}$, and tracing
out some of the output systems leaves $\omega_C$ fixed.

\begin{proposition}[Properties of the forging channel]\label{prop:channel}
The forging channel has the following properties.
\begin{enumerate}
\item (Channel) $\Lambda_{\omega_{BC}}$ is a channel, and $\Lambda_{\omega_{BC}}(\omega_C)=\omega_B^T$.
\item (Sublist property) If $B=B_1\cdots B_n$ and $S$ is a sublist, then
$\Tr_{B\setminus S}\circ\Lambda_{\omega_{BC}}=\Lambda_{\omega_{SC}}$.
\item (Classical states) If $\omega_{BC}=\sum_cp_c\,\omega_B^c\otimes|c\rangle\langle c|$ is classical
on $C$, then $\Lambda_{\omega_{BC}}(|c\rangle\langle c'|)=\delta_{cc'}\,(\omega^c_B)^T$.
\item (Maximally entangled states) Let $B$ and $C$ have dimension $d$ and identify them in the
fixed bases. For $|\Phi\rangle=d^{-1/2}\sum_{i=1}^d|i\rangle_B|i\rangle_C$, the channel built
from $|\Phi\rangle\langle\Phi|$ is the identity. More generally, the channel built from
$(U\otimes I)|\Phi\rangle$ for a unitary $U$ on $B$ is $Z\mapsto\overline U Z U^T$.
\end{enumerate}
\end{proposition}

\begin{proof}
\emph{Item 1.} Write $J(Y)=\bigl(\Tr_C[\omega_{BC}(I_B\otimes Y)]\bigr)^T$, so that
$\Lambda_{\omega_{BC}}=J\circ\T_{\omega_C}$. Expand $\omega_{BC}=\sum_{i,j}W_{ij}\otimes|i\rangle\langle j|$
with blocks $W_{ij}$ on $B$. Since $\Tr[|i\rangle\langle j|\,|k\rangle\langle l|]=\delta_{jk}\delta_{il}$,
we get $J(|k\rangle\langle l|)=W_{lk}^T$, and the Choi matrix of $J$ is
$\sum_{k,l}W_{lk}^T\otimes|k\rangle\langle l|=\omega_{BC}^T\ge0$. Hence $J$ is completely
positive~\cite[Theorem~2.22]{Watrous18},
and so is $\Lambda_{\omega_{BC}}$ by Lemma~\ref{lem:dlog}(1). For trace preservation, using
$\Tr_B\omega_{BC}=\omega_C$ and Lemma~\ref{lem:dlog}(2),(3),
\[
 \Tr\Lambda_{\omega_{BC}}(Z)=\Tr\bigl[\omega_C\,\T_{\omega_C}(Z)\bigr]=\Tr\bigl[\T_{\omega_C}(\omega_C)\,Z\bigr]=\Tr Z .
\]
Also $\Lambda_{\omega_{BC}}(\omega_C)=J(I)=\omega_B^T$.

\emph{Item 2.} In a product basis the transpose
on $B_1\cdots B_n$ is the tensor product of the transposes on the individual systems, so it commutes with
$\Tr_{B\setminus S}$; the partial trace passes inside $\Tr_C[\,\cdot\,(I\otimes Y)]$ and replaces
$\omega_{BC}$ by $\omega_{SC}$, while $\T_{\omega_C}$ depends only on $\omega_C$.

\emph{Items 3 and 4.} In the
classical case $\omega_C=\sum_cp_c|c\rangle\langle c|$, and by Lemma~\ref{lem:dlog} the operator
$\T_{\omega_C}(|c\rangle\langle c'|)$ is a multiple of $|c\rangle\langle c'|$, with factor $1/p_c$ when
$c=c'$. Moreover, $\Tr_C[\omega_{BC}(I\otimes|c\rangle\langle c'|)]=\delta_{cc'}p_c\,\omega^c_B$.
For $|\Phi\rangle$ we have $\T_{\omega_C}(Z)=dZ$ and
$\Tr_C[|\Phi\rangle\langle\Phi|(I\otimes dZ)]=\sum_{i,j}|i\rangle\langle j|Z_{ji}=Z^T$.
Applying $U$ on $B$ changes the last expression to $UZ^TU^*$, whose transpose is
$\overline U Z U^T$.
\end{proof}

If $\omega_C$ is singular on the original space $C$, let $P$ be the projection onto
$\supp\omega_C$. We use the same notation for the extension of the forging channel to $C$
given by
\[
 Z\longmapsto\Lambda_{\omega_{BC}}(PZP)+\Tr[(I_C-P)Z]\,\omega_B^T .
\]
Both terms are completely positive maps and their traces add to $\Tr Z$. The forged state
is unchanged. The sublist property still holds, since $P$ is the same for every sublist $S$
and $\Tr_{B\setminus S}\omega_B^T=\omega_S^T$.

\section{The forging lemma for LOCC}\label{sec:forging}

This section states and proves the forging lemma for LOCC measurements. The lemma compares an
LOCC measurement on $\omega_{AB}$ with the transposed measurement on the forged state of
Definition~\ref{def:forge}. Its proof, in Sections~\ref{sec:potential} and~\ref{sec:forging-proof}, is a potential
argument on the protocol tree.

\begin{lemma}[Forging lemma]\label{lem:forging}
Let $\omega_{ABC}$ be a state, and let $\M$ be an LOCC measurement between parties holding
$A$ and $B$. Then the forged state $\tilde\omega_{AB}=(\id_A\otimes\Lambda_{\omega_{BC}})(\omega_{AC})$
satisfies
\begin{equation}\label{eq:forge}
 D\bigl(\M(\omega_{AB})\,\big\|\,\M^{T_B}(\tilde\omega_{AB})\bigr)\ \le\ I(A:B\mid C)_\omega .
\end{equation}
\end{lemma}

\begin{figure}[ht]
\centering
\begin{tikzpicture}[>=Stealth, font=\small,
  src/.style={draw, rounded corners=2pt, minimum width=10mm, minimum height=31mm, fill=black!7},
  op/.style={draw, minimum width=12mm, minimum height=7mm, fill=white},
  party/.style={draw, minimum width=11mm, minimum height=6mm, fill=white, font=\scriptsize},
  meas/.style={draw, dashed, rounded corners=2pt},
  wire/.style={line width=.5pt},
  msg/.style={line width=.4pt, -{Stealth[length=3.5pt]}}]
\newcommand{\discard}[1]{%
  \draw[wire] #1 ++(0,-.16) -- ++(0,.32);
  \draw[wire] #1 ++(.07,-.10) -- ++(0,.20);
  \draw[wire] #1 ++(.14,-.04) -- ++(0,.08);}
\begin{scope}
 \node[src] (w) at (0,0) {$\omega_{ABC}$};
 \node[party] (a) at (3.2,1.15) {Alice};
 \node[party] (b) at (3.2,0) {Bob};
 \draw[wire] (w.east|-a) -- node[above,pos=.35] {$A$} (a.west);
 \draw[wire] (w.east|-b) -- node[above,pos=.35] {$B$} (b.west);
 \draw[wire] (w.east|-0,-1.15) -- node[above,pos=.6] {$C$} (1.6,-1.15);
 \discard{(1.6,-1.15)}
 \draw[msg] ([xshift=-2pt]a.south) -- ([xshift=-2pt]b.north);
 \draw[msg] ([xshift=2pt]b.north) -- ([xshift=2pt]a.south);
 \node[meas, fit=(a)(b), inner sep=5pt] (M) {};
 \node[above] at (M.north) {$\M$};
 \draw[wire,->] (M.east) -- ++(.6,0) node[right] {$\M(\omega_{AB})$};
 \node at (2.6,-2.1) {(a) the original state};
\end{scope}
\begin{scope}[xshift=78mm]
 \node[src] (w) at (0,0) {$\omega_{ABC}$};
 \node[party] (a) at (4.1,1.15) {Alice};
 \node[party] (b) at (4.1,0) {Bob};
 \node[op] (L) at (1.75,-1.15) {$\Lambda_{\omega_{BC}}$};
 \draw[wire] (w.east|-a) -- node[above,pos=.22] {$A$} (a.west);
 \draw[wire] (w.east|-b) -- node[above,pos=.55] {$B$} (1.1,0);
 \discard{(1.1,0)}
 \draw[wire] (w.east|-L) -- node[above,pos=.45] {$C$} (L.west);
 \draw[wire] (L.east) -| (2.75,0) -- node[above,pos=.3] {$B$} (b.west);
 \draw[msg] ([xshift=-2pt]a.south) -- ([xshift=-2pt]b.north);
 \draw[msg] ([xshift=2pt]b.north) -- ([xshift=2pt]a.south);
 \node[meas, fit=(a)(b), inner sep=5pt] (M) {};
 \node[above] at (M.north) {$\M^{T_B}$};
 \draw[wire,->] (M.east) -- ++(.6,0) node[right] {$\M^{T_B}(\tilde\omega_{AB})$};
 \node at (3.1,-2.1) {(b) the forged state};
\end{scope}
\end{tikzpicture}
\caption{The two experiments compared by the forging lemma (Lemma~\ref{lem:forging}). In~(a), an
LOCC measurement $\M$ between $A$ and $B$ is applied to $\omega_{AB}$, and $C$ is discarded. In~(b),
the system $B$ is discarded and replaced by the output of the forging channel
$\Lambda_{\omega_{BC}}$, which acts on $C$ alone, and the measurement is transposed on $B$. The
vertical arrows indicate classical communication in both directions. The relative entropy between
the two outcome distributions is at most $I(A:B\mid C)_\omega$.}
\label{fig:forging}
\end{figure}
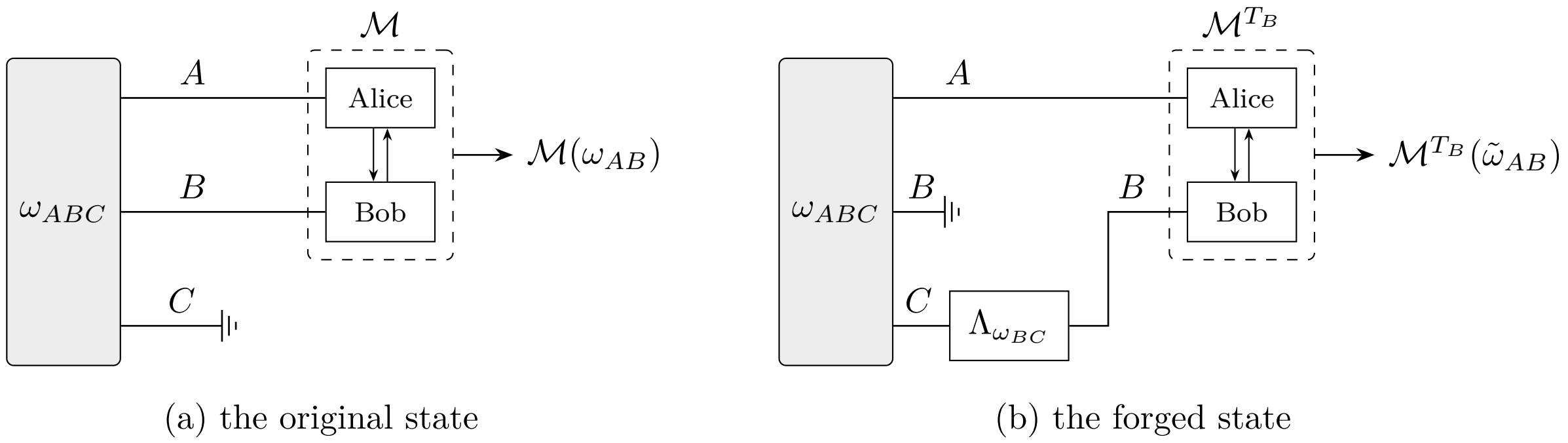

The forging channel produces a substitute for $B$ using only $C$ and the statistics $\omega_{BC}$.
For every LOCC measurement $\M$, the outcome distributions of $\M$ on the original state and
$\M^{T_B}$ on the forged state differ by at most $I(A:B\mid C)$ in relative entropy.
The channel does not depend on the measurement or on the number of rounds of
the protocol, and no dimension appears in the bound. The two experiments are depicted in
Figure~\ref{fig:forging}. We use the lemma through Pinsker's inequality, in the form
\begin{equation}\label{eq:forge-pinsker}
 \norm{\M(\omega_{AB})-\M^{T_B}(\tilde\omega_{AB})}_1\ \le\ \sqrt{2\,I(A:B\mid C)_\omega} .
\end{equation}

The transposition of the measurement on $B$ compensates for the transpose in the forging
channel. By Fact~\ref{lem:merge}, $\M^{T_B}$ is again an LOCC measurement,
so~\eqref{eq:forge} compares the outcome distributions of two LOCC measurements. In general, the
transposition restricts the forging lemma to measurements whose partial transposes are again
measurements.

\begin{remark}[Why the derivative of the logarithm]\label{rem:whyT}
For operators there are
several ways to divide by $\omega_C$, for example $Z\mapsto\omega_C^{-1/2}Z\omega_C^{-1/2}$, and
they all agree on operators commuting with $\omega_C$. The form of the
bound selects $\T_{\omega_C}$. The conditional mutual information is the combination of logarithms
\[
 I(A:B\mid C)_\omega=\Tr\bigl[\omega_{ABC}\bigl(\log\omega_{ABC}-\log\omega_{AC}-\log\omega_{BC}+\log\omega_C\bigr)\bigr],
\]
and the proof carries
this combination down to the leaves of the protocol. Inside a logarithm, division is performed by
differentiation, $\frac{d}{du}\log(\lambda+ux)|_{u=0}=x/\lambda$, and its matrix version
is $\T_{\omega_C}$. Other divisions are not covered by this argument.
\end{remark}

\begin{remark}[Relation to recoverability]\label{rem:recover}
Fawzi and Renner~\cite{FR15} showed that for every state $\omega_{ABC}$ there is a channel
$\mathcal R$ from $C$ to $BC$ such that the fidelity of $(\id_A\otimes\mathcal R)(\omega_{AC})$
with $\omega_{ABC}$ is bounded from below in terms of $I(A:B\mid C)$. Junge et
al.~\cite{JRSWW18} gave an explicit map of this kind, the rotated Petz map, which is determined by
$\omega_{BC}$. For this map, Sutter, Berta and Tomamichel~\cite{SBT17} proved that
\[
 D_{\mathrm M}\bigl(\omega_{ABC}\,\big\|\,(\id_A\otimes\mathcal R)(\omega_{AC})\bigr)
 \ \le\ I(A:B\mid C)_\omega ,
\]
where $D_{\mathrm M}$ is the measured relative entropy, the supremum over all measurements of the
relative entropy of the outcome distributions. Discarding $C$ after the recovery therefore gives
a substitute for $B$ that satisfies~\eqref{eq:forge} for every measurement on $AB$, without a
transposition.

The forging channel is a variant of this map. By~\cite[Lemma~3.4]{SBT17}, $\T_{\omega_C}$ is
the average of the rotated divisions by $\omega_C$ that the rotated Petz map uses. The two maps
differ in how $\omega_{BC}$ enters. The rotated Petz map conjugates by powers of $\omega_{BC}$,
whereas the forging channel multiplies by $\omega_{BC}$ once. It is therefore linear in
$\omega_{BC}$ for fixed $\omega_C$, which gives the compatibility with marginals of
Proposition~\ref{prop:channel}(2). The doubling step of Section~\ref{sec:definetti} relies on
this property, and we do not know how to obtain it from the rotated Petz map. The recoverability
theorems do not apply to the forging channel, and Lemma~\ref{lem:forging} takes their place
for LOCC measurements. The price is the transposition, which restricts the forging lemma to
measurements whose partial transposes are again measurements.
\end{remark}

\subsection{A potential on the protocol tree}\label{sec:potential}

\begin{figure}[t]
\centering
\begin{tikzpicture}[>=Stealth, font=\small,
  inner/.style={circle, draw, fill=black!7, minimum size=5.5mm, inner sep=0pt},
  leaf/.style={rectangle, draw, fill=white, minimum size=4.5mm, inner sep=0pt},
  edge/.style={line width=.5pt}]
\node[inner] (r) at (0,0) {};
\node[inner] (u) at (-1.7,-1.5) {$h$};
\node[inner] (v) at (1.7,-1.5) {};
\node[leaf] (u1) at (-2.55,-3) {};
\node[leaf] (u2) at (-1.7,-3) {};
\node[leaf] (u3) at (-.85,-3) {};
\node[leaf] (v1) at (1.1,-3) {};
\node[leaf] (v2) at (2.3,-3) {};
\foreach \p/\c in {r/u,r/v,u/u1,u/u2,u/u3,v/v1,v/v2} \draw[edge] (\p) -- (\c);
\node[below=1pt, font=\footnotesize] at (u1.south) {$hx$};
\node[below=1pt, font=\footnotesize] at (u2.south) {$hx'$};
\node[below=1pt, font=\footnotesize] at (u3.south) {$hx''$};
\node[anchor=east, font=\footnotesize] at (-3.2,0) {Alice acts};
\node[anchor=east, font=\footnotesize] at (-3.2,-1.5) {Bob acts};
\node[anchor=east, font=\footnotesize] at (-3.2,-3) {leaves};
\draw[densely dotted] (2.9,0) -- (3.7,0);
\draw[densely dotted] (2.9,-1.5) -- (3.7,-1.5);
\draw[densely dotted] (2.9,-3) -- (3.7,-3);
\node[anchor=west] at (4.35,0) {$I(A:B\mid C)_\omega$};
\node[anchor=east] at (4.35,-1.5) {$\ge$};
\node[anchor=west] at (4.35,-1.5) {$\displaystyle\sum_{h\text{ at depth }1}\F_h$};
\node[anchor=east] at (4.35,-3) {$\ge$};
\node[anchor=west] at (4.35,-3) {$\displaystyle\sum_{h\text{ leaf}}\F_h\;\;\ge\;\sum_{h\text{ leaf}}p_h\log\frac{p_h}{q_h}$};
\end{tikzpicture}
\caption{The potential argument in the proof of Lemma~\ref{lem:forging}. Every node $h$ of the
protocol tree carries the potential $\F_h$, which equals $I(A:B\mid C)_\omega$ at the root. The sum
of the potential over the children $hx,hx',\dots$ of a node $h$ does not exceed $\F_h$
(Lemma~\ref{lem:potential}), which gives the first two inequalities. At each leaf the potential
dominates the contribution $p_h\log(p_h/q_h)$ of that leaf to the relative entropy of the outcome
distributions (Lemma~\ref{lem:leaf}), which gives the last one.}
\label{fig:potential}
\end{figure}
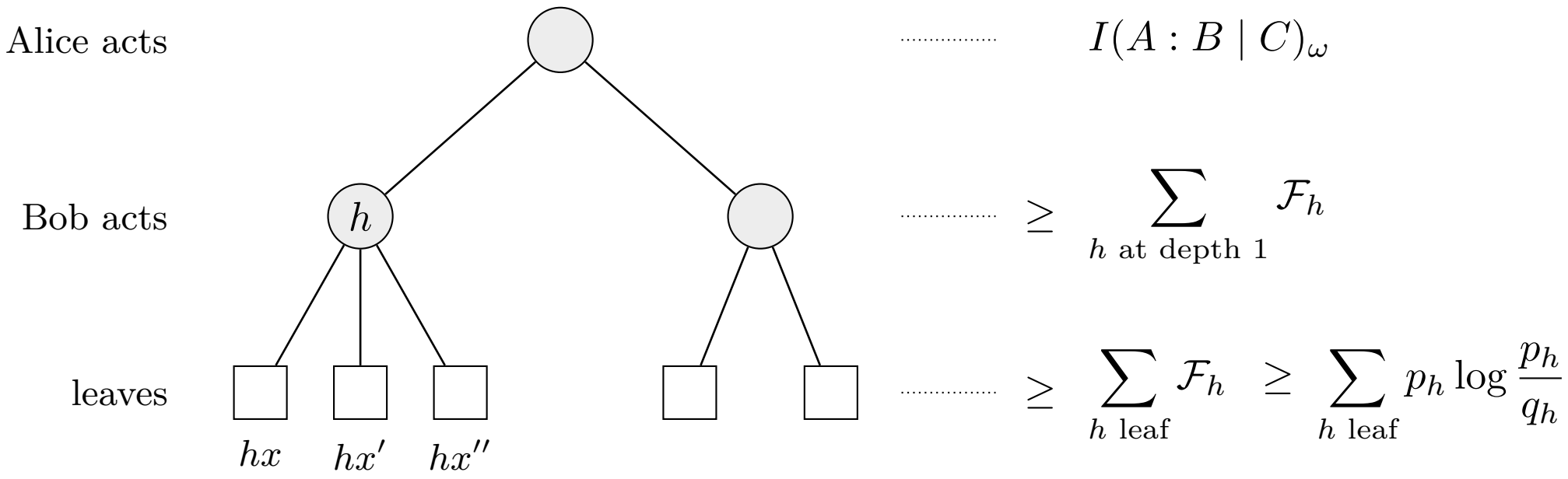

The proof assigns a potential to every node of the protocol tree. The potential equals
$I(A:B\mid C)_\omega$ at the root. It does not increase when a node is replaced by its children,
Lemma~\ref{lem:potential}, and at a leaf it dominates the contribution of that leaf to the
relative entropy of the two outcome distributions, Lemma~\ref{lem:leaf}. The argument is
summarized in Figure~\ref{fig:potential}.

Let the parties be Alice, holding $A$, and Bob, holding $B$, each with private memory. Fix a
finite LOCC protocol for $\M$. For a node $h$ of the protocol tree let $\cA_h$ and $\cB_h$ be the
compositions of Alice's and Bob's branch maps along the path to $h$, and let $A',B'$ be their
registers at $h$. Define the positive semidefinite operators
\[
 X_h=(\cA_h\otimes\cB_h\otimes\id_C)(\omega_{ABC}),\qquad
 L_h=(\cA_h\otimes\id_C)(\omega_{AC}),\qquad
 K_h=(\cB_h\otimes\id_C)(\omega_{BC})
\]
on $A'B'C$, $A'C$ and $B'C$. The probability of reaching $h$ is $\Tr X_h$. In $L_h$ we
apply only Alice's branch maps, with all of Bob's earlier messages fixed by $h$. Similarly,
in $K_h$ we apply only Bob's branch maps. Since $\cB_h$ is trace nonincreasing,
$\Tr_{B'}X_h\le L_h$, and similarly $\Tr_{A'}X_h\le K_h$. Hence $\supp X_h\subseteq\supp(L_h\otimes I_{B'})$
and $\supp X_h\subseteq\supp(I_{A'}\otimes K_h)$; indeed, if $L_hv=0$ then
$\Tr[X_h(|v\rangle\langle v|\otimes I)]\le\langle v|L_h|v\rangle=0$.

Define the \emph{potential}
\[
 \F(X,L,K)=\Tr X\bigl(\log X-\log L-\log K+\log\omega_C\bigr),
\]
with identity factors implicit and logarithms taken on supports, and write
$\F_h=\F(X_h,L_h,K_h)$ for its value at the node $h$. Equivalently,
\begin{equation}\label{eq:Fsplit}
\begin{split}
 \F(X,L,K)&=D(X\,\|\,L\otimes I_{B'})-\Tr\bigl[X_{B'C}(\log K-\log\omega_C)\bigr]\\
 &=D(X\,\|\,I_{A'}\otimes K)-\Tr\bigl[X_{A'C}(\log L-\log\omega_C)\bigr].
\end{split}
\end{equation}
At the root we have $\Tr[\omega_{ABC}\log\omega_{AC}]=-S(AC)$, by tracing out $B$, and similarly
for the other terms, so that
\[
 \F(\omega_{ABC},\omega_{AC},\omega_{BC})=-S(ABC)+S(AC)+S(BC)-S(C)=I(A:B\mid C)_\omega .
\]
For a classical distribution this is $D\bigl(p(a,b,c)\,\big\|\,p(a,c)\,p(b\mid c)\bigr)$, the
relative entropy between the true distribution and the forgery of Section~\ref{sec:overview}.
In a classical protocol, $\F_h$ agrees with the potential defined there as long as Alice and Bob
retain their inputs. If either party discards information about the input, the potential can
decrease even classically.

\begin{lemma}[The potential never increases]\label{lem:potential}
If the instrument at a node $h$ has outcomes $x$ leading to the children $hx$, then
\[
 \sum_x\F_{hx}\ \le\ \F_h ,\qquad\text{and consequently}\qquad
 \sum_{h\ \mathrm{leaf}}\F_h\ \le\ I(A:B\mid C)_\omega .
\]
\end{lemma}

\begin{proof}
Suppose Alice moves with instrument $(\cE_x)_x$ on her register. Then $X_{hx}=\cE_x(X_h)$,
$L_{hx}=\cE_x(L_h)$ and $K_{hx}=K_h$. Use the first form in~\eqref{eq:Fsplit}. The map
$Z\mapsto\sum_x\cE_x(Z)\otimes|x\rangle\langle x|$ is a channel, so by Lemma~\ref{lem:relent}(1),(3),
\[
 \sum_xD\bigl(X_{hx}\,\big\|\,L_{hx}\otimes I_{B'}\bigr)\le D\bigl(X_h\,\big\|\,L_h\otimes I_{B'}\bigr).
\]
The second term is linear in $X_{B'C}$ and $\sum_x\Tr_{A'}\cE_x(X_h)=\Tr_{A'}X_h$ because
$\sum_x\cE_x$ is trace preserving, so the second terms of the children add up to that of the parent.
If Bob moves, use the second form in~\eqref{eq:Fsplit}. Discarding residual registers at the end is
a one-outcome instrument and is covered by the same argument. The second statement follows by
induction over the tree, starting from the value at the root.
\end{proof}

\subsection{Proof of the forging lemma}\label{sec:forging-proof}

At a leaf $h$, after all residual registers are discarded, $X_h$, $L_h$ and $K_h$ are operators on
$C$, and with $E^A_h=\cA_h^*(I)$ and $E^B_h=\cB_h^*(I)$,
\[
 L_h=\Tr_A[(E^A_h\otimes I_C)\omega_{AC}],\qquad K_h=\Tr_B[(E^B_h\otimes I_C)\omega_{BC}],\qquad
 X_h\le L_h,\quad X_h\le K_h .
\]
The leaf is reached with probability $p_h=\Tr X_h$ under $\M$ on $\omega_{AB}$. By
Fact~\ref{lem:merge}, the same leaf is reached with probability
$q_h=\Tr[(E^A_h\otimes(E^B_h)^T)\tilde\omega_{AB}]$ under $\M^{T_B}$ on $\tilde\omega_{AB}$. Inserting the
definition of the forging channel and using $\Tr[E^TY^T]=\Tr[EY]$,
\begin{equation}\label{eq:q}
 q_h=\Tr\bigl[(E^B_h)^T\,\Lambda_{\omega_{BC}}(L_h)\bigr]=\Tr\bigl[(E^B_h\otimes I)\,\omega_{BC}\,(I\otimes\T_{\omega_C}(L_h))\bigr]
 =\Tr\bigl[K_h\,\T_{\omega_C}(L_h)\bigr].
\end{equation}
The transpose in the channel and the transpose in the measurement cancel.

\begin{lemma}[Leaf inequality]\label{lem:leaf}
Let $X,L,K\ge0$ be operators on $C$ with $X\le L$ and $X\le K$, let $\omega_C>0$, and put
\[
 p=\Tr X,\qquad q=\Tr\bigl[K\,\T_{\omega_C}(L)\bigr].
\]
Then
\[
 \F(X,L,K)\ \ge\ p\log\frac pq ,
\]
with the convention $0\log(0/q)=0$; in particular, $q>0$ whenever $p>0$.
\end{lemma}

\begin{proof}
\emph{Commuting case.} If $X,L,K,\omega_C$ are diagonal with entries $x_c,l_c,k_c,\lambda_c$, then
\[
 q=\sum_c\frac{l_c\,k_c}{\lambda_c},\qquad
 \F(X,L,K)=\sum_cx_c\log\frac{x_c\,\lambda_c}{l_c\,k_c}\ \ge\ p\log\frac pq
\]
by the log-sum inequality. In general we use the variational form
\[
 p\log\frac pq=\sup_{r>0}\,\bigl(p\log r+p-rq\bigr).
\]

\emph{General case, $K>0$.} Fix $r>0$. For $u>0$ compare the block-diagonal operators
$rK\oplus uX$ and $\omega_C\oplus uL$. Forgetting the label is a channel, so by
Lemma~\ref{lem:relent}(1)--(3),
\[
 g(u):=D(rK+uX\,\|\,\omega_C+uL)-D(rK\,\|\,\omega_C)-u\,D(X\|L)\ \le\ 0,
\]
and $g(0)=0$. Here $D(X\|L)<\infty$ because $X\le L$. Since $rK>0$ and $\omega_C>0$, $g$ is
differentiable at $0$, and Lemma~\ref{lem:dlog}(4),(5) give
\[
 g'(0)=\Tr\bigl[X(\log(rK)+I)\bigr]-\Tr[X\log\omega_C]-r\Tr\bigl[K\,\T_{\omega_C}(L)\bigr]-D(X\|L)\ \le\ 0 .
\]
Using $\log(rK)=(\log r)I+\log K$ and the definition of $\F$, this reads $\F(X,L,K)\ge p\log r+p-rq$.

\emph{General case, $K$ singular.} Apply the previous case to $K_\varepsilon=K+\varepsilon I$. As
$\varepsilon\to0$, $q_\varepsilon=\Tr[K_\varepsilon\T_{\omega_C}(L)]\to q$, and
$\Tr[X\log K_\varepsilon]\to\Tr[X\log K]$ because $X$ is supported in $\supp K$; hence
$\F(X,L,K_\varepsilon)\to\F(X,L,K)$, and $\F(X,L,K)\ge p\log r+p-rq$ for every $r>0$.

\emph{Conclusion.} If $p=0$ then $X=0$ and both sides vanish. If $p>0$ and $q=0$, letting
$r\to\infty$ contradicts the finiteness of $\F$; so $q>0$, and $r=p/q$ gives $\F\ge p\log(p/q)$.
\end{proof}

\begin{proof}[Proof of Lemma~\ref{lem:forging}]
The leaf probabilities $(p_h)$ and $(q_h)$ are probability distributions, since $\M$ and $\M^{T_B}$
are POVMs and $\omega_{AB},\tilde\omega_{AB}$ are states. By Lemma~\ref{lem:leaf}, \eqref{eq:q} and
Lemma~\ref{lem:potential},
\[
 D\bigl((p_h)_h\,\big\|\,(q_h)_h\bigr)=\sum_hp_h\log\frac{p_h}{q_h}\le\sum_h\F_h\le I(A:B\mid C)_\omega .
\]
The reported outcome is a function of the leaf, and a classical channel does not increase relative
entropy. This proves~\eqref{eq:forge} for finite protocols, which define all LOCC measurements here.
\end{proof}

The derivative of the logarithm enters at the leaves. The proof of Lemma~\ref{lem:leaf} uses
\[
 -\frac{d}{du}D(K\|\omega_C+uL)\Big|_{u=0}=\Tr[K\,\T_{\omega_C}(L)] ,
\]
and for the operators $K_h,L_h$ at a leaf the right side is the probability $q_h$ of reaching
that leaf in the forged experiment, by~\eqref{eq:q}. There is no loss per message, since
replacing a node by its children can only decrease the sum of the potentials. A rare branch can be very informative conditioned on reaching it,
but the potential uses the unnormalized operator $X_h$, whose trace is the probability of
reaching $h$.

\section{LOCC de Finetti from the forging lemma}\label{sec:definetti}

In Sections~\ref{sec:doubling} and~\ref{sec:limit}, $\rho$ is a state on $AB^{6m}$ that is
exchangeable on the $B$ systems, and $1\le k\le m$. Throughout this section,
$H_k=S(A)+(k-1)S(B)$ is the quantity~\eqref{eq:Hk}, and for a measurement $\M$ with parties
$A,B_1,\dots,B_k$ we write $\M^{T_{B^k}}$ for
the measurement transposed on the $k$ parties holding $B$ systems.

\subsection{The doubling step}\label{sec:doubling}

\begin{proposition}[Doubling step]\label{prop:doubling}
There is a channel $\Psi$ from $B^{6m}$ to $B^{12m}$, depending only on $\rho_{B^{6m}}$ and in
particular not on $k$ or on any measurement, such that the state $\rho'=(\id_A\otimes\Psi)(\rho)$ on
$AB^{12m}$ has the following properties.
\begin{enumerate}
\item $\rho'$ is exchangeable on the $B$ systems, $\rho'_A=\rho_A$, and its single-system marginal is
$\rho'_B=\rho_B^T$.
\item For every $1\le k\le m$ and every LOCC measurement $\M$ with parties $A,B_1,\dots,B_k$,
\[
 \norm{\M(\rho_{AB^k})-\M^{T_{B^k}}(\rho'_{AB^k})}_1\ \le\ 2\sqrt{\frac{3kH_k}{m}} .
\]
\end{enumerate}
\end{proposition}

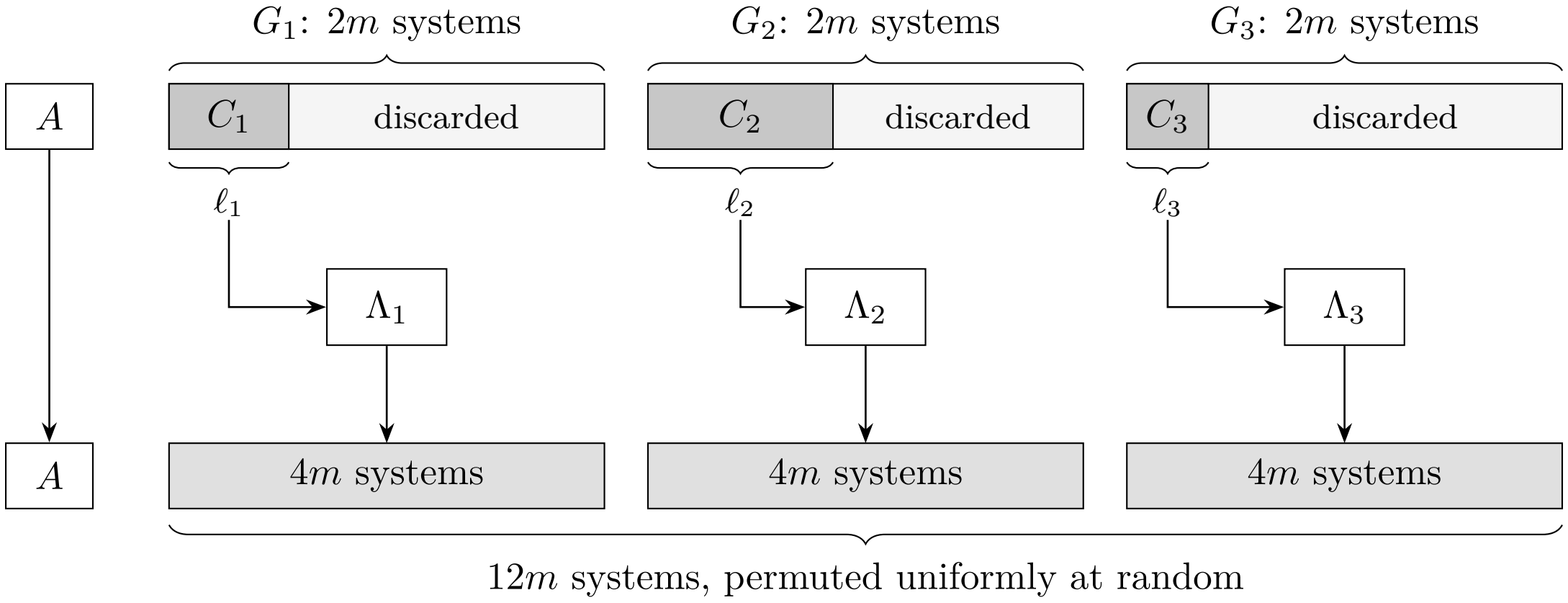
\begin{figure}[t]
\centering
\begin{tikzpicture}[>=Stealth, font=\small,
  grp/.style={draw, minimum height=6mm, inner sep=0pt},
  op/.style={draw, minimum width=11mm, minimum height=7mm, fill=white},
  wire/.style={line width=.5pt}]
\node[grp, minimum width=8mm] (At) at (0,0) {$A$};
\node[grp, minimum width=8mm] (Ab) at (0,-3.3) {$A$};
\draw[wire,->] (At) -- (Ab);
\foreach \i/\x/\w in {1/1.1/1.1, 2/5.5/1.7, 3/9.9/.75} {
  \draw[fill=black!4] (\x,-.3) rectangle ++(4,.6);
  \draw[fill=black!22] (\x,-.3) rectangle ++(\w,.6);
  \node at (\x+.5*\w,0) {$C_\i$};
  \node[font=\footnotesize] at (\x+.5*\w+2,0) {discarded};
  \draw[decorate, decoration={brace, amplitude=4pt}] (\x,.42) -- node[above=4pt] {$G_\i$: $2m$ systems} ++(4,0);
  \draw[decorate, decoration={brace, amplitude=3pt, mirror}] (\x,-.42) -- node[below=3pt, font=\footnotesize] {$\ell_\i$} ++(\w,0);
  \node[op] (L\i) at (\x+2,-1.75) {$\Lambda_\i$};
  \draw[wire,->] (\x+.5*\w,-.95) |- (L\i.west);
  \draw[fill=black!12] (\x,-3.6) rectangle ++(4,.6);
  \node at (\x+2,-3.3) {$4m$ systems};
  \draw[wire,->] (L\i.south) -- (\x+2,-3.0);
}
\draw[decorate, decoration={brace, amplitude=5pt, mirror}] (1.1,-3.75) -- node[below=6pt] {$12m$ systems, permuted uniformly at random} (13.9,-3.75);
\end{tikzpicture}
\caption{One doubling step (Proposition~\ref{prop:doubling}). The $B$ systems of $\rho$ are divided
into three groups $G_1,G_2,G_3$ of $2m$ systems. In the group $G_i$, a prefix $C_i$ of uniformly
random length $\ell_i\in\{0,\dots,m-1\}$ is kept and the remaining systems are discarded; the forging
channel $\Lambda_i$ maps $C_i$ to $4m$ systems. The $12m$ output systems are then permuted uniformly
at random. The system $A$ is not acted upon.}
\label{fig:doubling}
\end{figure}

\begin{proof}
\emph{Construction.} Split the $B$ systems into three groups $G_1,G_2,G_3$ of $2m$ consecutive
systems. Independently for each $i$, draw $\ell_i$ uniformly from $\{0,\dots,m-1\}$, keep the first
$\ell_i$ systems of $G_i$ (the prefix $C_i$), discard the rest of $G_i$, and apply the forging channel
$\Lambda_i$ whose template is the marginal of $\rho$ on $\ell_i+4m$ of the $B$ systems, read as a
prefix of $\ell_i$ systems followed by a list of $4m$ output systems. The template exists because
$\ell_i+4m\le5m\le6m$, and by exchangeability it does not depend on which systems are used. The
output consists of $12m$ systems. Let $\Psi$ be this map averaged over $(\ell_1,\ell_2,\ell_3)$ and
followed by a uniformly random permutation of the $12m$ outputs. The construction is depicted in
Figure~\ref{fig:doubling}.

Nothing acts on $A$, so $\rho'_A=\rho_A$. The input of $\Lambda_i$ is the marginal of $\rho$ on
$C_i$, which is the $C$-marginal of its template, so by Proposition~\ref{prop:channel}(1),(2) every
output system has marginal $\rho_B^T$. Exchangeability of $\rho'$ follows from the final permutation.

\emph{Reduction.} $\rho'_{AB^k}$ is the average, over ordered selections of $k$ distinct output
systems and over $\ell=(\ell_1,\ell_2,\ell_3)$, of the state of $A$ and the selected outputs before
the final permutation, while $\M(\rho_{AB^k})$ does not depend on the selection. By convexity of the
norm it suffices to fix a selection, with $s_i$ systems in the output of group $i$, $s_1+s_2+s_3=k$,
and to bound the expectation over $\ell$ of the distance for that selection. We do not fix $\ell$: the
bound for a single $\ell$ need not be small.

\emph{Hybrid.} Fix $\ell$. For $t=0,1,2,3$ let $\tau_t$ be the state of $A$ and of the $k$ parties holding $B$ systems in
which the selected systems of groups $1,\dots,t$ are the forged outputs and those of groups
$t+1,\dots,3$ are replaced by $s_i$ original systems of $G_i$. For the group processed next we take
the systems $B_{\ell_i+1}\cdots B_{\ell_i+s_i}$ of $G_i$ right after its prefix; they lie in $G_i$
because $\ell_i+s_i\le m-1+k\le 2m-1$. The choice of original systems does not matter: the channels
already applied act on systems of other groups, and $\rho$ is invariant under permutations within
each untouched group, so the joint state of $A$, the forged systems and an untouched group is
invariant under permutations of that group. Thus $\tau_0=\rho_{AB^k}$, and $\tau_3$ is the state of
the selection for this $\ell$. Let $\M_t$ be $\M$ transposed on the selected parties of groups
$1,\dots,t$; it is LOCC by Fact~\ref{lem:merge}(2), and $\M_3=\M^{T_{B^k}}$. By the triangle inequality,
\[
 \norm{\M(\tau_0)-\M_3(\tau_3)}_1\le\sum_{t=1}^3\norm{\M_{t-1}(\tau_{t-1})-\M_t(\tau_t)}_1 .
\]

\emph{One term is one forgery.} If $s_t=0$, the $t$-th term is zero. Otherwise write $s=s_t$
and $\ell=\ell_t$. Let $C=B^\ell$ be the prefix of $G_t$ and $B=B_{\ell+1}\cdots B_{\ell+s}$
the original systems standing in for the selection. Let $U$ consist of $A$ and the other $k-s$
selected parties as they are in $\tau_{t-1}$, and let $\omega_{UBC}$ be their joint state
with $B$ and $C$. The group $G_t$ is untouched in $\tau_{t-1}$, so
$\omega_{BC}$ is the marginal of $\rho$ on $\ell+s$ systems, which by exchangeability is the
marginal of the template of $\Lambda_t$ on the prefix and any $s$ outputs. By the sublist property,
$\Lambda_t$ followed by discarding the unselected outputs is $\Lambda_{\omega_{BC}}$, so the
restriction of $\tau_t$ is $(\id_U\otimes\Lambda_{\omega_{BC}})(\omega_{UC})=\tilde\omega_{UB}$, while
that of $\tau_{t-1}$ is $\omega_{UB}$. Merge the parties of $U$ into one and the $s$
parties of $B$ into another; by Fact~\ref{lem:merge}(1) $\M_{t-1}$ is an LOCC measurement
between them, and $\M_t=\M_{t-1}^{T_B}$. Lemma~\ref{lem:forging} and Pinsker's inequality give
\[
 \norm{\M_{t-1}(\tau_{t-1})-\M_t(\tau_t)}_1\le\sqrt{2\,I(U:B_{\ell+1}\cdots B_{\ell+s}\mid B^\ell)} .
\]

\emph{Averaging over $\ell_t$.} The system $U$ depends on $\ell_1,\dots,\ell_{t-1}$ but not on
$\ell_t$. Write $a_j=I(U:B_j\mid B^{j-1})$ for the systems of $G_t$ in order, $j=1,\dots,2m$. By the
chain rule, the conditional mutual information above is the window sum
$\sum_{j=\ell+1}^{\ell+s}a_j$. As $\ell$ ranges over $0,\dots,m-1$, each $j$ lies in at most $s$
windows, and all windows lie in $G_t$. By Fact~\ref{lem:budget} and subadditivity, since $U$
consists of $A$ and $k-s\le k-1$ systems of entropy $S(B)$, as $S(\rho_B^T)=S(\rho_B)$,
\[
 \sum_{\ell=0}^{m-1}I(U:B_{\ell+1}\cdots B_{\ell+s}\mid B^\ell)\le s\sum_{j=1}^{2m}a_j\le 2s\,S(U)\le 2s\,H_k .
\]
By concavity of the square root,
\[
 \Exp_{\ell_t}\sqrt{2\,I(U:B_{\ell+1}\cdots B_{\ell+s}\mid B^\ell)}\ \le\ \sqrt{\frac{4sH_k}{m}}
 =2\sqrt{\frac{s_tH_k}{m}} ,
\]
uniformly in the other $\ell_i$.

\emph{Summing.} By Cauchy--Schwarz, $\sum_t\sqrt{s_t}\le\sqrt{3k}$. Hence
\[
 \Exp_\ell\,\norm{\M(\tau_0)-\M^{T_{B^k}}(\tau_3)}_1\ \le\ 2\sqrt{\frac{3kH_k}{m}} ,
\]
and the reduction completes the proof.
\end{proof}

\begin{corollary}[Iteration]\label{cor:iterate}
Let $\rho^{(0)}=\rho$, and for $j\ge0$ let $\rho^{(j+1)}$ be obtained from $\rho^{(j)}$ by
Proposition~\ref{prop:doubling} with $2^jm$ in place of $m$. For every even $j$, $\rho^{(j)}$ is a state on
$AB^{6\cdot2^jm}$, exchangeable on the $B$ systems, with $\rho^{(j)}_A=\rho_A$ and single-system marginal
$\rho_B$, and for every $1\le k\le m$,
\[
 \norm{\rho_{AB^k}-\rho^{(j)}_{AB^k}}_{\LOCC}\ \le\ 12\sqrt{\frac{kH_k}{m}} .
\]
\end{corollary}

\begin{proof}
$\rho^{(j)}$ has $6\cdot2^jm$ systems, so the step with $2^jm$ in place of $m$ applies, and $k\le m\le2^jm$.
The entropies $S(A)$ and $S(B)$ do not change, as $S(\rho_B^T)=S(\rho_B)$, so $H_k$ is the same at every step.
Step $j$ transposes the measurement once more and costs at most $2\sqrt{3kH_k/(2^jm)}$, for measurements that are
alternately $\M$ and $\M^{T_{B^k}}$, all LOCC. By the triangle inequality the total is at most
$2\sqrt{3kH_k/m}\sum_{i\ge0}2^{-i/2}$. For even $j$ the transposes cancel, the single-system marginal is
$(\rho_B^T)^T=\rho_B$, and taking the supremum over $\M$ gives the claim, since
$2\sqrt3\sum_{i\ge0}2^{-i/2}=2\sqrt3/(1-2^{-1/2})<12$.
\end{proof}

\subsection{Infinitely long lists}\label{sec:limit}

\begin{proposition}[De Finetti theorem in trace norm]\label{prop:limit}
Let $\psi$ be a state on $AB^n$ that is exchangeable on the $B$ systems, with $n\ge m$. There is a
finite ensemble $(p_w,\sigma^A_w,\sigma^B_w)$ of states on $A$ and on $B$, with
$\sum_wp_w\sigma^A_w=\psi_A$ and $\sum_wp_w\sigma^B_w=\psi_B$, such that
\[
 \Bigl\lVert\psi_{AB^m}-\sum_wp_w\,\sigma^A_w\otimes(\sigma^B_w)^{\otimes m}\Bigr\rVert_1
 \ \le\ 2m\,c_B\sqrt{\frac{\log\bigl(d_A\,d_B^{\,m-1}\bigr)}{n-m+1}} ,
\]
where $c_B$ is the constant of Section~\ref{sec:ic}.
\end{proposition}

\begin{proof}
Let $U=AB^{m-1}$ and write $F_t=B_{m-1+t}$ for the remaining $r=n-m+1$ systems,
$t=1,\dots,r$. We call these the far systems. Let $\D$ be the informationally complete
measurement fixed in Section~\ref{sec:ic}.

\emph{A nearly independent system.} If every far system were measured with $\D$, with outcomes
$Y_1,\dots,Y_r$, the chain rule, data processing and Fact~\ref{lem:budget} would give
$\sum_{t=1}^rI(U:Y_t\mid Y_{<t})=I(U:Y_1\cdots Y_r)\le2S(U)$. Choose $t$ with
$I(U:Y_t\mid W)\le2S(U)/r$, where $W=Y_{<t}$.

\emph{Conditioning.} Measure only $F_1,\dots,F_{t-1}$. Outcome $w$ has probability $p_w$
and leaves a conditional state $\psi^w$. Put $\sigma^A_w=\psi^w_A$, $\sigma^B_w=\psi^w_{F_t}$
and $\Delta_w=\psi^w_{UF_t}-\psi^w_U\otimes\sigma^B_w$. Then $(\id_U\otimes\D)(\Delta_w)$ is the measured
joint state minus the product of its marginals. By Lemma~\ref{lem:ic}, Pinsker's inequality,
Lemma~\ref{lem:record} and concavity,
\[
 \varepsilon:=\sum_wp_w\norm{\Delta_w}_1\le c_B\sum_wp_w\sqrt{2D\bigl(\psi^w_{UY_t}\,\|\,\psi^w_U\otimes\psi^w_{Y_t}\bigr)}
 \le c_B\sqrt{2I(U:Y_t\mid W)}\le c_B\sqrt{\frac{4S(U)}{r}} .
\]

\emph{Exchangeability survives.} The measurement commutes with permutations of the unmeasured
systems $B_1,\dots,B_{m-1},F_t$, under which $\psi$ is invariant. Thus each $\psi^w$ is
invariant under these permutations. Write $\psi^w_{AB^i}$ for the state of $A$ and any
$i\le m$ of these systems. In particular, we may take the $i$-th system to be $F_t$.

\emph{Telescoping.} For $1\le i\le m$, tracing out the part of $U$ beyond $AB^{i-1}$ gives
$\norm{\psi^w_{AB^i}-\psi^w_{AB^{i-1}}\otimes\sigma^B_w}_1\le\norm{\Delta_w}_1$. Since
\[
 \psi^w_{AB^m}-\sigma^A_w\otimes(\sigma^B_w)^{\otimes m}
 =\sum_{i=1}^m\bigl(\psi^w_{AB^i}-\psi^w_{AB^{i-1}}\otimes\sigma^B_w\bigr)\otimes(\sigma^B_w)^{\otimes(m-i)}
\]
and $\norm{Z\otimes\sigma}_1=\norm Z_1$ for a state $\sigma$, averaging over $w$ gives the bound
$m\varepsilon$. Forgetting $W$ leaves the marginal on $UF_t$ unchanged. By exchangeability
this marginal is $\psi_{AB^m}$, so $\sum_wp_w\sigma^A_w=\psi_A$ and
$\sum_wp_w\sigma^B_w=\psi_B$. Finally $S(U)\le\log(d_Ad_B^{m-1})$, the logarithm of the dimension of $U$.
\end{proof}

\subsection{Proof of Theorem~\ref{thm:main}}\label{sec:proofmain}

Let $\rho$ be a state on $AB^N$ that is exchangeable on the $B$ systems, as in
Theorem~\ref{thm:main}. We prove a stronger form of~\eqref{eq:main}, with entropies in place of
dimensions and an explicit constant: the left side is at most $24\sqrt3\,\sqrt{kH_k/N}$, and for $N\ge6$ it is at most
$12\sqrt{kH_k/m}$ with $m=\lfloor N/6\rfloor$. This implies~\eqref{eq:main} because
$H_k\le\log(d_Ad_B^{k-1})$. The main case is $k\le m$, where we iterate the doubling step and
apply Proposition~\ref{prop:limit} in the limit. The other cases follow from Pinsker's
inequality.

\begin{proof}
\emph{The case $N<6$.} Take the ensemble with the single element $\sigma^A=\rho_A$, $\sigma^B=\rho_B$.
Since $\rho_{AB^k}$ has marginals $\rho_A$ on $A$ and $\rho_B$ on each $B$ system,
\[
 D\bigl(\rho_{AB^k}\,\big\|\,\rho_A\otimes\rho_B^{\otimes k}\bigr)=S(A)+kS(B)-S(AB^k)\le H_k+S(AB^{k-1})\le2H_k,
\]
where the first inequality is the Araki--Lieb inequality $S(B_k)-S(AB^k)\le S(AB^{k-1})$ and
the second is subadditivity. By Pinsker's inequality,
\[
 \norm{\rho_{AB^k}-\rho_A\otimes\rho_B^{\otimes k}}_{\LOCC}
 \ \le\ \norm{\rho_{AB^k}-\rho_A\otimes\rho_B^{\otimes k}}_1
 \ \le\ 2\sqrt{H_k}\ \le\ 2\sqrt5\,\sqrt{\frac{kH_k}{N}} .
\]

From now on let $N\ge6$ and $m=\lfloor N/6\rfloor\ge1$.

\emph{The case $k\le m$.} The marginal of $\rho$ on $AB^{6m}$ is exchangeable on the $B$ systems and
has the same marginals as $\rho$ on $A$, on a single $B$ system, and on $AB^k$ for $k\le m$. Let
$\rho^{(j)}$ be the states obtained by applying Corollary~\ref{cor:iterate} to this marginal. For even $j$, apply
Proposition~\ref{prop:limit} to $\psi=\rho^{(j)}$, which has $n=6\cdot2^jm$ systems, $\psi_A=\rho_A$
and $\psi_B=\rho_B$. This gives mixtures
$\tau^{(j)}=\sum_wp^{(j)}_w\,\sigma^A_w\otimes(\sigma^B_w)^{\otimes m}$ with exact averages $\rho_A$,
$\rho_B$ and $\norm{\rho^{(j)}_{AB^m}-\tau^{(j)}}_1\to0$ as $j\to\infty$; here $m$, $c_B$ and the
dimensions are fixed while $n\to\infty$.

Consider the vectors
$v(\sigma^A,\sigma^B)=\bigl(\sigma^A\otimes(\sigma^B)^{\otimes m},\,\sigma^A,\,\sigma^B\bigr)$ as
$(\sigma^A,\sigma^B)$ ranges over pairs of states. They form a compact subset of a finite-dimensional
real vector space, so its convex hull $\Omega$ is compact. Every $(\tau^{(j)},\rho_A,\rho_B)$ lies in $\Omega$.
Pass to a subsequence with $\tau^{(j)}\to\tau$; then $(\tau,\rho_A,\rho_B)\in\Omega$, and by
Carath\'eodory's theorem there is a finite ensemble $(p_i,\sigma^A_i,\sigma^B_i)$ with
$\tau=\sum_ip_i\,\sigma^A_i\otimes(\sigma^B_i)^{\otimes m}$, $\sum_ip_i\sigma_i^A=\rho_A$ and
$\sum_ip_i\sigma_i^B=\rho_B$. For every $k$ write $\tau_k=\sum_ip_i\,\sigma^A_i\otimes(\sigma^B_i)^{\otimes k}$, which for
$k\le m$ is the marginal of $\tau$ on $AB^k$. For $k\le m$, since the LOCC
norm is at most the trace norm and both contract under partial trace,
\[
 \norm{\rho_{AB^k}-\tau_k}_{\LOCC}\le\norm{\rho_{AB^k}-\rho^{(j)}_{AB^k}}_{\LOCC}
 +\norm{\rho^{(j)}_{AB^m}-\tau^{(j)}}_1+\norm{\tau^{(j)}-\tau}_1 .
\]
Along the subsequence the last two terms tend to zero, and the first is at most $12\sqrt{kH_k/m}$ by
Corollary~\ref{cor:iterate}. The ensemble was built once, for $m$ systems, so it does not depend on
$k$ or on the measurement.

\emph{The case $k>m$.} Use the same ensemble. Both $\rho_{AB^k}$ and $\tau_k$ have marginals $\rho_A$
on $A$ and $\rho_B$ on each $B$ system, so for $\theta\in\{\rho_{AB^k},\tau_k\}$,
\[
 D\bigl(\theta\,\big\|\,\rho_A\otimes\rho_B^{\otimes k}\bigr)=S(A)_\theta+kS(B)-S(AB^k)_\theta\le kS(B)+S(B^k)_\theta\le2kS(B),
\]
where the first inequality is the Araki--Lieb inequality $S(A)-S(AB^k)\le S(B^k)$. Pinsker's
inequality and the triangle inequality give
\[
 \norm{\rho_{AB^k}-\tau_k}_{\LOCC}\ \le\ \norm{\rho_{AB^k}-\tau_k}_1\ \le\ 4\sqrt{kS(B)}\ \le\ 12\sqrt{\frac{kH_k}{m}} ,
\]
where the last inequality holds because $k-1\ge m$ and hence $H_k\ge mS(B)$.

\emph{Conversion to $N$.} For $N\ge6$, $m=\lfloor N/6\rfloor\ge N/12$ because $\lfloor x\rfloor\ge x/2$
for $x\ge1$. Hence $12\sqrt{kH_k/m}\le12\sqrt{12}\sqrt{kH_k/N}=24\sqrt3\sqrt{kH_k/N}$.
\end{proof}

\section{PPT and separable measurements}\label{sec:ppt}

The proof of the forging lemma in Section~\ref{sec:forging} follows the protocol tree of the
measurement. Once we have the lemma, the proof in Section~\ref{sec:definetti} uses only that
LOCC measurements are closed under merging parties and under transposition on any subset of
the parties. Both properties hold for measurements with positive partial transpose (PPT).
We show that the forging lemma holds for these measurements as well, with the same forging
channel. Separable measurements lie between LOCC and PPT measurements, so they are covered as a
special case.

\begin{definition}[PPT and separable measurements]\label{def:ppt}
Let $\M=(M_z)_z$ be a finite POVM on the systems of parties $P_0,\dots,P_k$.
\begin{enumerate}
\item $\M$ is a \emph{PPT measurement} if $M_z^{T_S}\ge0$ for every outcome $z$ and every set $S$ of
parties.
\item $\M$ is a \emph{separable measurement} if every effect $M_z$ is a finite sum of product
operators $E^{(0)}\otimes\cdots\otimes E^{(k)}$, where each $E^{(j)}$ is a positive semidefinite
operator on the system of $P_j$.
\end{enumerate}
As before, $\M(\rho)$ denotes the distribution $(\Tr[M_z\rho])_z$ of the outcome of $\M$ on a state
$\rho$. The \emph{PPT norm} and the \emph{SEP norm} of the difference of two states $\rho$ and
$\sigma$ on these systems are
\[
 \norm{\rho-\sigma}_{\PPT}=\sup_{\M\text{ PPT}}\,\norm{\M(\rho)-\M(\sigma)}_1 ,
 \qquad
 \norm{\rho-\sigma}_{\SEP}=\sup_{\M\text{ separable}}\,\norm{\M(\rho)-\M(\sigma)}_1 ,
\]
where the suprema are taken over all PPT measurements and over all separable measurements with
parties $P_0,\dots,P_k$, respectively.
\end{definition}

For two parties $A,B$ it suffices to check that $M_z^{T_B}\ge0$, since $M_z^{T_A}$ is its
transpose. Every separable measurement is PPT, since each of its effects is a sum of tensor
products of positive semidefinite operators, and every LOCC measurement is separable, as we saw in
Section~\ref{sec:locc}. Consequently, for all states $\rho$ and $\sigma$,
\begin{equation}\label{eq:norm-chain}
 \norm{\rho-\sigma}_{\LOCC}\ \le\ \norm{\rho-\sigma}_{\SEP}\ \le\ \norm{\rho-\sigma}_{\PPT}\ \le\ \norm{\rho-\sigma}_1 .
\end{equation}
In both definitions the condition is on all the effects of the measurement, including both effects
in the case of a two-outcome measurement. There is no assumption on the state.

\begin{lemma}[Forging lemma for PPT measurements]\label{lem:ppt-forging}
Let $\omega_{ABC}$ be a state and let $\M$ be a PPT measurement between $A$ and $B$. Then the
forged state $\tilde\omega_{AB}=(\id_A\otimes\Lambda_{\omega_{BC}})(\omega_{AC})$ of
Definition~\ref{def:forge} satisfies
\[
 D\bigl(\M(\omega_{AB})\,\big\|\,\M^{T_B}(\tilde\omega_{AB})\bigr)
 \ \le\ I(A:B\mid C)_\omega .
\]
\end{lemma}

Here $\M^{T_B}=(M_z^{T_B})_z$, which is again a PPT measurement.

\begin{corollary}[De Finetti theorem for PPT measurements]\label{cor:ppt}
Let $\rho$ be a state on $AB^N$ that is exchangeable on the $B$ systems. There is a finite ensemble
$(p_i,\sigma_i^A,\sigma_i^B)$ of states on $A$ and on $B$, with $\sum_ip_i\sigma_i^A=\rho_A$ and
$\sum_ip_i\sigma_i^B=\rho_B$, such that, simultaneously for all $1\le k\le N$,
\[
 \Bigl\lVert\rho_{AB^k}-\sum_ip_i\,\sigma_i^A\otimes(\sigma_i^B)^{\otimes k}\Bigr\rVert_{\PPT}
 \ \le\ 24\sqrt3\,\sqrt{\frac{kH_k}{N}},
\]
where the PPT norm is taken with parties $A,B_1,\dots,B_k$ and $H_k=S(A)+(k-1)S(B)$ is the
quantity~\eqref{eq:Hk}. One may take the ensemble constructed in the proof of
Theorem~\ref{thm:main}.
\end{corollary}

\begin{proof}
A subset of the merged parties is a union of original parties. Also, transposing first on $S$
and then on $T$ is the same as transposing on the symmetric difference of $S$ and $T$. Thus
PPT measurements are closed under the two operations of Fact~\ref{lem:merge}. At each step
of the hybrid in Proposition~\ref{prop:doubling}, apply Lemma~\ref{lem:ppt-forging} to the
two merged parties. This gives the same bound for the same doubling channel. The iteration and the
passage to the limit in Section~\ref{sec:proofmain} now apply verbatim, since the PPT norm is
bounded by the trace norm and discarding systems amounts to tensoring the effects with identities.
\end{proof}

\begin{corollary}[Separable measurements]\label{cor:sep}
Lemma~\ref{lem:ppt-forging} holds for every separable measurement $\M$ between $A$ and $B$, and
Corollary~\ref{cor:ppt} holds with the SEP norm in place of the PPT norm. In particular, if $\rho$
is an exchangeable state on $N$ systems of dimension $d_B$, then there is a mixture of
product states $\sigma^{\otimes k}$ whose distance from the $k$-system marginal of $\rho$ is
\[
 O\biggl(k\sqrt{\frac{\log d_B}{N}}\biggr)
\]
in the SEP norm, simultaneously for all $1\le k\le N$.
\end{corollary}

\begin{proof}
The first two statements follow from the inclusion of the separable measurements in the PPT
measurements and from~\eqref{eq:norm-chain}. For the last one, apply Corollary~\ref{cor:ppt} with
trivial $A$, so that $H_k=(k-1)S(B)\le k\log d_B$.
\end{proof}

Together with Theorem~\ref{thm:main}, Corollary~\ref{cor:sep} answers the question of Li and
Smith~\cite{LiSmith15} for both classes of measurements that they mention, with the distance of
the outcome distributions in place of their relative entropy.

\subsection{A quadratic expression for relative entropy}

We turn to the proof of Lemma~\ref{lem:ppt-forging}. For LOCC, the potential at the root
bounds the sum of the potentials at the leaves. A general PPT measurement need not admit an
LOCC protocol tree, so we work directly with the effects $M_z$ and their partial transposes.

The proof has three steps. First, Lemma~\ref{lem:ppt-quadratic} gives an integral formula for
relative entropy. At each scale $t>0$, the integrand is a trace term minus the minimum of a
quadratic objective. When we express the conditional mutual information as a difference of
relative entropies in~\eqref{eq:ppt-difference}, the trace terms cancel, leaving a difference
of two minima. Second, Lemma~\ref{lem:ppt-candidate} uses the measurement to construct a
candidate for the minimum being subtracted. This gives an upper bound on that minimum and
hence a lower bound on the difference. Positivity of $M_z$ controls the first term of the
objective and positivity of $M_z^{T_B}$ controls the second. Third, Lemma~\ref{lem:ppt-scale}
identifies the two outcome probabilities in the two terms of this bound. For each outcome, the
probability in the original experiment is the limit of the first term as $t\to\infty$, and the
probability in the forged experiment is the integral of the second term against $dt/t$. We
then rescale $t$ separately
for each outcome and optimize over the scale factors to obtain the relative entropy bound.

Write $\langle U,V\rangle=\Tr[U^*V]$ and $\norm U_2^2=\langle U,U\rangle$ for the
Hilbert--Schmidt inner product and norm. For $X,Y\ge0$ on the same space and $t>0$, let
\[
 m_t(X,Y)=\min_Z\left\{\norm{(I-Z)\sqrt X}_2^2+t\norm{\sqrt Y Z}_2^2\right\},
\]
where the minimum is over all operators $Z$ on that space.

\begin{lemma}[Quadratic expression]\label{lem:ppt-quadratic}
If $\supp X\subseteq\supp Y$, then
\begin{equation}\label{eq:ppt-quadratic}
 D(X\|Y)=\int_0^\infty\left(\frac{t}{1+t}\Tr X-m_t(X,Y)\right)\frac{dt}{t}.
\end{equation}
Moreover, if $X=\sum_x xP_x$ is the spectral decomposition of $X$, then a minimizer in the
definition of $m_t(X,Y)$ is
\[
 Z_t(X,Y)=\sum_{x>0}x\,(xI+tY)^{-1}P_x .
\]
\end{lemma}

\begin{proof}
Let $(e_i)$ be an eigenbasis of $Y$ with eigenvalues $y_i$ and $(f_j)$ an eigenbasis of $X$ with
eigenvalues $x_j$. With $c_{ij}=\langle e_i,f_j\rangle$ and $z_{ij}=\langle e_i,Zf_j\rangle$,
\[
 \norm{(I-Z)\sqrt X}_2^2+t\norm{\sqrt Y Z}_2^2
 =\sum_{i,j}\bigl(x_j|c_{ij}-z_{ij}|^2+ty_i|z_{ij}|^2\bigr),
\]
and the entries $z_{ij}$ can be chosen independently. For $x_j>0$ the minimum of the term $(i,j)$
is $tx_jy_i|c_{ij}|^2/(x_j+ty_i)$, attained at $z_{ij}=x_jc_{ij}/(x_j+ty_i)$. For $x_j=0$ it is
zero, attained at $z_{ij}=0$. This gives the stated minimizer. For $x,y>0$,
\[
 \int_0^\infty\left(\frac{t}{1+t}-\frac{ty}{x+ty}\right)\frac{dt}{t}=\log\frac xy .
\]
Multiply by $x_j|c_{ij}|^2$ and sum over the entries. Since $\sum_i|c_{ij}|^2=1$, the first terms
add up to $\frac{t}{1+t}\Tr X$. The entries with $x_j>0$ and $y_i=0$ have $c_{ij}=0$ by the
support assumption, and the sum on the right is $\Tr[X(\log X-\log Y)]$.
\end{proof}

\subsection{Proof of the forging lemma for PPT measurements}

Throughout this subsection $\omega_{ABC}$ is a state, $\M=(M_z)_z$ is a PPT measurement between
$A$ and $B$, and
\[
 X=\omega_{ABC},\qquad L=\omega_{AC},\qquad K=\omega_{BC},\qquad \varphi=\omega_C,
\]
with $C$ restricted to the support of $\varphi$. As in~\eqref{eq:Fsplit}, identity factors are
implicit. Since $L$ and $K$ are marginals of $X$, the support of $X$ is contained in the support
of each of $L$ and $K$ on $ABC$. By Lemma~\ref{lem:ppt-quadratic},
\begin{equation}\label{eq:ppt-difference}
 I(A:B\mid C)_\omega
 =D(X\|L)-D(K\|\varphi)
 =\int_0^\infty\bigl(m_t(K,\varphi)-m_t(X,L)\bigr)\frac{dt}{t}.
\end{equation}
For an operator $W$ on $BC$, the objective defining $m_t(X,L)$ evaluated at $I_A\otimes W$ is
exactly the objective defining $m_t(K,\varphi)$ at $W$, by tracing out $A$. Let
$W_t=Z_t(K,\varphi)$ be the minimizer of Lemma~\ref{lem:ppt-quadratic} for $m_t(K,\varphi)$.
Taking $W=W_t$ proves that the integrand in~\eqref{eq:ppt-difference} is nonnegative. To obtain
the relative entropy of the outcomes we will use a different scale for each outcome. We write
\[
 p_z=\Tr[M_z\,\omega_{AB}],\qquad q_z=\Tr[M_z^{T_B}\,\tilde\omega_{AB}]
\]
for the probabilities of the outcome $z$ in the two experiments of Lemma~\ref{lem:ppt-forging}.

\begin{lemma}[Candidate from a PPT measurement]\label{lem:ppt-candidate}
Let $V_z$ be an operator on $BC$ for each outcome $z$. Then, for every $t>0$,
\[
 m_t(X,L)\ \le\
 \sum_z\Bigl(\norm{\sqrt{M_z}(I-V_z)\sqrt X}_2^2+t\,\Tr\bigl[L\,M_zV_zV_z^*\bigr]\Bigr).
\]
\end{lemma}

\begin{proof}
For any POVM $(E_z)_z$ and vectors $v_z$,
\begin{equation}\label{eq:ppt-cauchy}
 \Bigl\lVert\sum_z E_z v_z\Bigr\rVert^2\ \le\ \sum_z\langle v_z,E_z v_z\rangle .
\end{equation}
Indeed, take the inner product with a unit vector $v$ and apply Cauchy--Schwarz to the two
lists of vectors $\sqrt{E_z}v$ and $\sqrt{E_z}v_z$, using $\sum_z E_z=I$.

We apply~\eqref{eq:ppt-cauchy} to two measurements. The first is $\M=(M_z)_z$. The second acts
on the space of operators on $ABC$ with the Hilbert--Schmidt inner product. Expand each effect
as $M_z=\sum_i P_{zi}\otimes Q_{zi}$, with Hermitian factors on $A$ and $B$, and define
\[
 \widehat M_z(U)=\sum_i Q_{zi}\,U\,P_{zi}.
\]
Multiplication by $Q_{zi}$ on the left acts as $Q_{zi}$ on the row index of $B$, and
multiplication by $P_{zi}$ on the right acts as $P_{zi}^T$ on the column index of $A$. On these
two indices $\widehat M_z$ is therefore the operator $\sum_i P_{zi}^T\otimes Q_{zi}=M_z^{T_A}$,
and it acts as the identity on the other indices. Since $M_z^{T_A}$ is the transpose of
$M_z^{T_B}\ge0$, the map $\widehat M_z$ is positive semidefinite, and $\sum_z\widehat M_z=\id$.
This is where we use the PPT assumption. Moreover, for every operator $V$ on $BC$,
\begin{equation}\label{eq:ppt-cross}
 \widehat M_z(\sqrt L\,V)=\sqrt L\,M_zV ,
\end{equation}
since $Q_{zi}$ commutes with $\sqrt L$ and $P_{zi}$ commutes with $V$.

Now consider the candidate $Z=\sum_z M_zV_z$ in the minimum defining $m_t(X,L)$. Since
$\sum_zM_z=I$, we have $(I-Z)\sqrt X=\sum_z M_z(I-V_z)\sqrt X$, and~\eqref{eq:ppt-cauchy} for
$\M$, applied column by column, gives
\[
 \norm{(I-Z)\sqrt X}_2^2\ \le\ \sum_z\norm{\sqrt{M_z}(I-V_z)\sqrt X}_2^2 .
\]
By~\eqref{eq:ppt-cross}, $\sqrt L Z=\sum_z\widehat M_z(\sqrt L\,V_z)$,
and~\eqref{eq:ppt-cauchy} for $(\widehat M_z)_z$ gives
\[
 \norm{\sqrt L Z}_2^2\ \le\ \sum_z\langle\sqrt L\,V_z,\widehat M_z(\sqrt L\,V_z)\rangle
 =\sum_z\Tr\bigl[L\,M_zV_zV_z^*\bigr],
\]
where the equality uses~\eqref{eq:ppt-cross} once more.
\end{proof}

\begin{lemma}[Common scale]\label{lem:ppt-scale}
For $t>0$ let
\[
 a_z(t)=\norm{\sqrt{M_z}(I-W_t)\sqrt X}_2^2,\qquad
 b_z(t)=\Tr\bigl[L\,M_zW_tW_t^*\bigr].
\]
Then
\begin{enumerate}
\item $\sum_z\bigl(a_z(t)+t\,b_z(t)\bigr)=m_t(K,\varphi)$ for every $t>0$;
\item $a_z(t)\to0$ as $t\to0$, and $a_z(t)\to p_z$ as $t\to\infty$;
\item $\int_0^\infty b_z(t)\,dt=q_z$.
\end{enumerate}
\end{lemma}

\begin{proof}
\emph{Item 1.} Since $\sum_zM_z=I$, we have $\sum_za_z(t)=\norm{(I-W_t)\sqrt X}_2^2$ and
$\sum_zb_z(t)=\norm{\sqrt L\,W_t}_2^2$. Thus the sum is the objective defining $m_t(X,L)$
at $I_A\otimes W_t$, which is the objective defining $m_t(K,\varphi)$ at its minimizer $W_t$.

\emph{Item 2.} Write $K=\sum_\lambda\lambda P_\lambda$, so that
$W_t=\sum_{\lambda>0}\lambda(\lambda I+t\varphi)^{-1}P_\lambda$. As $t\to0$, $W_t$ tends to the
support projection of $K$, which fixes $\sqrt X$ on the left. As $t\to\infty$, $W_t\to0$ since
$\varphi>0$, and $\norm{\sqrt{M_z}\sqrt X}_2^2=p_z$.

\emph{Item 3.} In $W_tW_t^*$ the projections $P_\lambda$ occur next to one another, so the terms
with distinct eigenvalues vanish. Substituting $u=\lambda/t$ in each remaining term and
using~\eqref{eq:Tdef} gives
\begin{align*}
 \int_0^\infty W_tW_t^*\,dt
 &=\sum_{\lambda>0}\int_0^\infty
     \lambda^2(\lambda I+t\varphi)^{-1}P_\lambda(\lambda I+t\varphi)^{-1}\,dt\\
 &=\sum_{\lambda>0}\lambda\int_0^\infty
     (\varphi+uI)^{-1}P_\lambda(\varphi+uI)^{-1}\,du
 =\T_\varphi(K),
\end{align*}
where $\T_\varphi$ acts on $C$ alone. Consequently
\[
 \int_0^\infty b_z(t)\,dt=\Tr[L M_z\T_\varphi(K)]=q_z .
\]
For the last equality, expand $M_z$ in product operators and apply~\eqref{eq:q} to each term
by linearity, using the self-adjointness of $\T_\varphi$ from Lemma~\ref{lem:dlog}(2).
\end{proof}

Item 3 explains why the same forging channel appears here. Integrating $W_tW_t^*$ over $t>0$
gives $\T_\varphi(K)$, where $\T_\varphi$ is the derivative of the matrix logarithm from
Lemma~\ref{lem:dlog} used to define the channel.

\begin{proof}[Proof of Lemma~\ref{lem:ppt-forging}]
Fix $r_z>0$ for each outcome $z$. By Lemma~\ref{lem:ppt-candidate} with $V_z=W_{t/r_z}$,
\[
 m_t(X,L)\ \le\ \sum_z\bigl(a_z(t/r_z)+t\,b_z(t/r_z)\bigr).
\]
Subtracting this from the identity of Lemma~\ref{lem:ppt-scale}(1) gives
\begin{equation}\label{eq:ppt-scales}
 m_t(K,\varphi)-m_t(X,L)
 \ \ge\ \sum_z\bigl(a_z(t)-a_z(t/r_z)+t[b_z(t)-b_z(t/r_z)]\bigr).
\end{equation}
We integrate both sides against $dt/t$. By Lemma~\ref{lem:ppt-scale}(2),
\[
 \int_0^\infty\bigl(a_z(t)-a_z(t/r_z)\bigr)\frac{dt}{t}=p_z\log r_z .
\]
Indeed, integrating first from $\varepsilon$ to $R$ and changing variables leaves the integral
of $a_z(t)/t$ from $R/r_z$ to $R$ minus that from $\varepsilon/r_z$ to $\varepsilon$. By the
substitution $t\mapsto r_zt$ in the second term and Lemma~\ref{lem:ppt-scale}(3),
\[
 \int_0^\infty t\,[b_z(t)-b_z(t/r_z)]\,\frac{dt}{t}
 =(1-r_z)\int_0^\infty b_z(t)\,dt=(1-r_z)\,q_z .
\]
Together with~\eqref{eq:ppt-difference}, we obtain
\[
 I(A:B\mid C)_\omega\ \ge\ \sum_z\bigl(p_z\log r_z+(1-r_z)q_z\bigr).
\]
Since $\sum_z p_z=\sum_z q_z=1$, the supremum over the $r_z$ is $D(p\|q)$, by the same scalar
optimization as in Lemma~\ref{lem:leaf}. In particular, $p_z>0$ and $q_z=0$ are impossible,
since we could let $r_z\to\infty$.
\end{proof}

\section{Applications}\label{sec:app}

\paragraph{Unentangled proofs.}
Consider a polynomial-time quantum verifier that, on input $x$ of length $n$, receives
$k=k(n)$ unentangled proofs of polynomial length. As usual, $k$ is computable in polynomial
time from $1^n$. Write $(M_x,I-M_x)$ for the verifier's measurement on the proofs, with
$M_x$ the accepting effect. For $\mathsf C\in\{\LOCC,\SEP,\PPT\}$, let $\QMA^{\mathsf C}(k)$
be the class of promise problems with such a verifier of completeness $2/3$ and soundness
$1/3$ whose measurement belongs to $\mathsf C$. We take the $k$ proofs as the parties in
the definitions of Sections~\ref{sec:locc} and~\ref{sec:ppt}.

\begin{theorem}\label{thm:qma2}
For every polynomially bounded $k=k(n)\ge2$,
\[
 \QMA^{\LOCC}(k)=\QMA^{\SEP}(k)=\QMA^{\PPT}(k)=\QMA .
\]
\end{theorem}

\begin{proof}
A verifier may ignore all but one proof. Together with the inclusions of measurement
classes, this gives
$\QMA\subseteq\QMA^{\LOCC}(k)\subseteq\QMA^{\SEP}(k)\subseteq\QMA^{\PPT}(k)$.
For the reverse inclusion we use the construction of Li and Smith~\cite[Corollary~6]{LiSmith15}.
The idea is to put all $k$ proofs in each block and take the $k$ inputs to the verifier from
different blocks.

Consider a PPT verifier with $k$ proofs of $m\ge1$ qubits each, padding shorter proofs if necessary.
A block $B=R_1\cdots R_k$ contains $k$ registers of $m$ qubits each. The new verifier receives
a single proof on $N=c_0k^3m$ blocks, for a sufficiently large absolute constant $c_0$. It chooses an ordered list of $k$ distinct blocks uniformly
at random and runs the original verifier on register $R_i$ of the $i$-th chosen block,
$i=1,\dots,k$. On a yes instance the prover can put the same tuple of honest proofs in
every block, preserving completeness.

On a no instance, let $\rho$ be the result of averaging an arbitrary proof over permutations
of the $N$ blocks. The chosen blocks have joint state $\rho_{B^k}$. The measurement on these
blocks is PPT, since its effects are $M_x$ and $I-M_x$ tensored with identities on the unused
registers, and transposing any subset of the blocks transposes precisely the corresponding proof
registers in the original effects. By Corollary~\ref{cor:ppt} with trivial $A$ and
$S(B)\le km\log 2$, the state $\rho_{B^k}$ is within $O\bigl(\sqrt{k^3m/N}\bigr)$ in the PPT norm
of a mixture of states $\sigma^{\otimes k}$, where each $\sigma$ is a state on $B$. On
$\sigma^{\otimes k}$ the original verifier receives
$\sigma_{R_1}\otimes\cdots\otimes\sigma_{R_k}$, a product of $k$ proofs, so it accepts with
probability at most $1/3$. Thus the soundness is at most $1/2$ for sufficiently large $c_0$. The
new proof has $Nkm=O(k^4m^2)$ qubits, and the gap between completeness $2/3$ and soundness $1/2$
is amplified in the standard way~\cite{KSV02}.
\end{proof}

The conditions in $\QMA^{\SEP}(k)$ and $\QMA^{\PPT}(k)$ are two-sided: both the accepting
effect $M_x$ and the rejecting effect $I-M_x$ are separable, respectively have positive partial
transpose. For two proofs, Harrow and Montanaro~\cite{HM13}
consider the one-sided condition, in which only $M_x$ is required to be separable, and prove that
it does not restrict the power of the verifier: the resulting class equals $\QMA(2)$. Separability
of $M_x$ does not imply separability of $I-M_x$, and by Theorem~\ref{thm:qma2} the two conditions
define different classes unless $\QMA(2)=\QMA$.

\paragraph{Optimization over separable states.}
For an operator $0\le M\le I$ on $AB$, let $h_{\SEP}(M)$ denote the maximum of $\Tr[M\sigma]$ over
separable states $\sigma_{AB}$. For a verifier with two unentangled proofs and accepting effect
$M$, this is the maximum acceptance probability. Let $h_N(M)$ denote the maximum of $\Tr[M\rho]$
over $N$-extendible states $\rho_{AB}$. It is the value of a semidefinite program in $d_Ad_B^N$
dimensions, whose constraints are those of the $N$-th level of the hierarchy of Doherty, Parrilo
and Spedalieri~\cite{DPS04}, and $h_{\SEP}(M)\le h_N(M)$ because separable states are
$N$-extendible. Suppose that $(M,I-M)$ is an LOCC measurement. Then
$\lvert\Tr[M(\rho-\sigma)]\rvert\le\frac12\norm{\rho-\sigma}_{\LOCC}$ for all states $\rho$ and
$\sigma$, and Theorem~\ref{thm:bipartite} gives
\[
 h_{\SEP}(M)\ \le\ h_N(M)\ \le\ h_{\SEP}(M)+O\biggl(\sqrt{\frac{\log d_A}{N}}\biggr).
\]
Thus $N=O(\varepsilon^{-2}\log d_A)$ suffices to compute $h_{\SEP}(M)$ within $\varepsilon$, in
time $\exp\bigl(O(\varepsilon^{-2}\log d_A\log d_B)\bigr)$, which is quasipolynomial in the
dimension for constant $\varepsilon$. This is the algorithm of Brand\~ao, Christandl and
Yard~\cite[Theorem~2]{BCY11b}, with Theorem~\ref{thm:bipartite} in place of the one-way
bound~\eqref{eq:bcy} in the analysis. The algorithm takes only the matrix $M$ as input, and the
LOCC protocol enters only in the analysis. By Corollaries~\ref{cor:ppt} and~\ref{cor:sep}, the
same guarantee holds when $(M,I-M)$ is a separable or a PPT measurement, in the two-sided sense
above.

\paragraph{Interactive quantum advantage.}
In their work on the cryptographic foundations of interactive quantum advantage, Tomer and
Zhandry~\cite{TomerZhandry25} need a de Finetti theorem for fully interactive LOCC measurements, and they
state it as a conjecture~\cite[Conjecture~1]{TomerZhandry25}: for all polynomially bounded
functions $q$, $\nu$ and $k$ of the security parameter there is a polynomially bounded function
$n$ such that, for every exchangeable state $\rho$ on $n$ systems of $k$ qubits each, the
$q$-system marginal of $\rho$ is within LOCC distance $1/\nu$ of a mixture of product states
$\sigma^{\otimes q}$. Theorem~\ref{thm:main} with trivial $A$ proves this conjecture with
$n=O(q^2k\nu^2)$, because its bound for the $q$-system marginal is $O(q\sqrt{k/n})$. Tomer and
Zhandry use the theorem of Li and Smith~\cite{LiSmith15}, which covers fully one-way LOCC, for
four-message proofs of quantumness, and their result for proofs of quantumness with any constant
number of rounds assumes the conjecture~\cite[Theorem~8.2]{TomerZhandry25}. That result therefore
holds unconditionally.

\section*{Acknowledgments}
GPT-6.3 provided a first proof of the LOCC de Finetti theorem. Aiming for a simple and intuitive
proof, we iterated on it. Through further exchanges, we came to understand the argument and
reorganized it into the modular form given here. We find that separating the forging lemma from
the doubling argument makes it clearer how the proof extends from LOCC to PPT measurements. We
rewrote the manuscript and polished it with the assistance of Claude. All the de Finetti theorems
of this paper are formalized in Lean, and the formalization is available at
\url{https://github.com/Granha/locc_lean}.

\bibliographystyle{alpha}
\bibliography{refs}

@article{DiaconisFreedman80,
  author  = {Persi Diaconis and David Freedman},
  title   = {Finite Exchangeable Sequences},
  journal = {The Annals of Probability},
  volume  = {8},
  number  = {4},
  pages   = {745--764},
  year    = {1980},
  doi     = {10.1214/aop/1176994663}
}

@article{Stormer69,
  author  = {Erling St{\o}rmer},
  title   = {Symmetric states of infinite tensor products of {$C^*$}-algebras},
  journal = {Journal of Functional Analysis},
  volume  = {3},
  pages   = {48--68},
  year    = {1969},
  doi     = {10.1016/0022-1236(69)90050-0}
}

@article{HudsonMoody76,
  author  = {R. L. Hudson and G. R. Moody},
  title   = {Locally normal symmetric states and an analogue of de {F}inetti's theorem},
  journal = {Zeitschrift f{\"u}r Wahrscheinlichkeitstheorie und verwandte Gebiete},
  volume  = {33},
  pages   = {343--351},
  year    = {1976},
  doi     = {10.1007/BF00534784}
}

@article{CavesFuchsSchack02,
  author  = {Carlton M. Caves and Christopher A. Fuchs and R{\"u}diger Schack},
  title   = {Unknown quantum states: The quantum de {F}inetti representation},
  journal = {Journal of Mathematical Physics},
  volume  = {43},
  pages   = {4537},
  year    = {2002},
  doi     = {10.1063/1.1494475},
  eprint  = {quant-ph/0104088}
}

@article{KonigRenner05,
  author  = {Robert K{\"o}nig and Renato Renner},
  title   = {A de {F}inetti representation for finite symmetric quantum states},
  journal = {Journal of Mathematical Physics},
  volume  = {46},
  pages   = {122108},
  year    = {2005},
  eprint  = {quant-ph/0410229}
}

@article{CKMR07,
  author  = {Matthias Christandl and Robert K{\"o}nig and Graeme Mitchison and Renato Renner},
  title   = {One-and-a-half quantum de {F}inetti theorems},
  journal = {Communications in Mathematical Physics},
  year    = {2007},
  doi     = {10.1007/s00220-007-0189-3},
  eprint  = {quant-ph/0602130}
}

@misc{JeronimoWuXu26,
  author  = {Fernando Granha Jeronimo and Pei Wu and Haochen Xu},
  title   = {Optimal Quantum de {F}inetti Theorems via Argmax Rounding},
  year    = {2026},
  eprint  = {2608.02590},
  howpublished = {arXiv:2608.02590}
}

@article{DPS04,
  author  = {Andrew C. Doherty and Pablo A. Parrilo and Federico M. Spedalieri},
  title   = {Complete family of separability criteria},
  journal = {Physical Review A},
  volume  = {69},
  pages   = {022308},
  year    = {2004},
  doi     = {10.1103/PhysRevA.69.022308},
  eprint  = {quant-ph/0308032}
}

@article{BCY11,
  author  = {Fernando G. S. L. Brand{\~a}o and Matthias Christandl and Jon Yard},
  title   = {Faithful squashed entanglement},
  journal = {Communications in Mathematical Physics},
  year    = {2011},
  doi     = {10.1007/s00220-011-1302-1},
  eprint  = {1010.1750}
}

@article{BrandaoHarrow17,
  author  = {Fernando G. S. L. Brand{\~a}o and Aram W. Harrow},
  title   = {Quantum de {F}inetti theorems under local measurements with applications},
  journal = {Communications in Mathematical Physics},
  year    = {2017},
  doi     = {10.1007/s00220-017-2880-3},
  eprint  = {1210.6367},
  note    = {Conference version in STOC 2013, doi:10.1145/2488608.2488718}
}

@article{LiSmith15,
  author  = {Ke Li and Graeme Smith},
  title   = {Quantum de {F}inetti theorem under fully-one-way adaptive measurements},
  journal = {Physical Review Letters},
  volume  = {114},
  pages   = {160503},
  year    = {2015},
  doi     = {10.1103/PhysRevLett.114.160503},
  eprint  = {1408.6829}
}

@misc{TomerZhandry25,
  author  = {Kabir Tomer and Mark Zhandry},
  title   = {On the Cryptographic Foundations of Interactive Quantum Advantage},
  year    = {2025},
  eprint  = {2510.05082},
  howpublished = {arXiv:2510.05082}
}

@book{Watrous18,
  author    = {John Watrous},
  title     = {The Theory of Quantum Information},
  publisher = {Cambridge University Press},
  year      = {2018}
}

@article{SBT17,
  author  = {David Sutter and Mario Berta and Marco Tomamichel},
  title   = {Multivariate trace inequalities},
  journal = {Communications in Mathematical Physics},
  year    = {2017},
  doi     = {10.1007/s00220-016-2778-5},
  eprint  = {1604.03023}
}

@article{FR15,
  author  = {Omar Fawzi and Renato Renner},
  title   = {Quantum conditional mutual information and approximate {M}arkov chains},
  journal = {Communications in Mathematical Physics},
  year    = {2015},
  eprint  = {1410.0664}
}

@article{HM13,
  author  = {Aram W. Harrow and Ashley Montanaro},
  title   = {Testing product states, quantum {M}erlin--{A}rthur games and tensor optimization},
  journal = {Journal of the ACM},
  year    = {2013},
  eprint  = {1001.0017}
}

@book{KSV02,
  author    = {Alexei Yu. Kitaev and Alexander H. Shen and Mikhail N. Vyalyi},
  title     = {Classical and Quantum Computation},
  series    = {Graduate Studies in Mathematics},
  volume    = {47},
  publisher = {American Mathematical Society},
  year      = {2002}
}

@article{DLT02,
  author  = {David P. DiVincenzo and Debbie W. Leung and Barbara M. Terhal},
  title   = {Quantum data hiding},
  journal = {IEEE Transactions on Information Theory},
  year    = {2002},
  eprint  = {quant-ph/0103098}
}

@article{EW02,
  author  = {Tilo Eggeling and Reinhard F. Werner},
  title   = {Hiding classical data in multipartite quantum states},
  journal = {Physical Review Letters},
  year    = {2002},
  eprint  = {quant-ph/0203004}
}

@article{Lie73,
  author  = {Elliott H. Lieb},
  title   = {Convex trace functions and the {W}igner--{Y}anase--{D}yson conjecture},
  journal = {Advances in Mathematics},
  volume  = {11},
  number  = {3},
  pages   = {267--288},
  year    = {1973}
}

@article{AL70,
  author  = {Huzihiro Araki and Elliott H. Lieb},
  title   = {Entropy inequalities},
  journal = {Communications in Mathematical Physics},
  volume  = {18},
  number  = {2},
  pages   = {160--170},
  year    = {1970},
  doi     = {10.1007/BF01646092}
}

@article{JRSWW18,
  author  = {Marius Junge and Renato Renner and David Sutter and Mark M. Wilde and Andreas Winter},
  title   = {Universal recovery maps and approximate sufficiency of quantum relative entropy},
  journal = {Annales Henri Poincar{\'e}},
  volume  = {19},
  number  = {10},
  pages   = {2955--2978},
  year    = {2018},
  doi     = {10.1007/s00023-018-0716-0},
  eprint  = {1509.07127}
}

@inproceedings{CSWY01,
  author    = {Amit Chakrabarti and Yaoyun Shi and Anthony Wirth and Andrew Chi-Chih Yao},
  title     = {Informational complexity and the direct sum problem for simultaneous message complexity},
  booktitle = {Proceedings of the 42nd Annual IEEE Symposium on Foundations of Computer Science (FOCS)},
  pages     = {270--278},
  year      = {2001}
}

@article{BBCR13,
  author  = {Boaz Barak and Mark Braverman and Xi Chen and Anup Rao},
  title   = {How to compress interactive communication},
  journal = {SIAM Journal on Computing},
  volume  = {42},
  number  = {3},
  pages   = {1327--1363},
  year    = {2013}
}

@article{BYJKS04,
  author  = {Ziv Bar-Yossef and T. S. Jayram and Ravi Kumar and D. Sivakumar},
  title   = {An information statistics approach to data stream and communication complexity},
  journal = {Journal of Computer and System Sciences},
  volume  = {68},
  number  = {4},
  pages   = {702--732},
  year    = {2004}
}

@inproceedings{BCY11b,
  author    = {Fernando G. S. L. Brand{\~a}o and Matthias Christandl and Jon Yard},
  title     = {A quasipolynomial-time algorithm for the quantum separability problem},
  booktitle = {Proceedings of the 43rd Annual ACM Symposium on Theory of Computing (STOC)},
  pages     = {343--352},
  year      = {2011},
  doi       = {10.1145/1993636.1993683},
  eprint    = {1011.2751}
}

\appendix

\section{The two-sided de Finetti theorem}\label{sec:two-sided}

In this appendix we prove Theorem~\ref{thm:intro-two} in the stronger form of
Theorem~\ref{thm:two-sided}. We consider a joint extension of $\rho_{AB}$ to a state $\rho$ on $A^M B^N$ that is
invariant under permutations of the $A$ systems and, independently, under permutations of
the $B$ systems, that is, to a separately exchangeable state. We write $\rho_A$ and
$\rho_B$ for the marginals on a single system of each kind, and $S(A)$ and $S(B)$ for their
entropies.

To approximate $\rho_{AB}$, we could discard all but one $A$ system and apply
Corollary~\ref{cor:ppt}, or do the same with $A$ and $B$ interchanged. To use both extensions,
apply the chain rule twice. For $1\le p\le M$ and $1\le q\le N$ we have
\begin{equation}\label{eq:double-chain}
 \sum_{a=0}^{p-1}\sum_{b=0}^{q-1}
 I(A_{a+1}:B_{b+1}\mid A^aB^b)=I(A^p:B^q).
\end{equation}
Choose $a$ and $b$ independently and uniformly from the two ranges in the sum. By
Lemma~\ref{lem:ppt-forging}, the relative entropy cost of forging $A_{a+1}$ from $A^aB^b$
in a measurement with $B_{b+1}$ is at most $I(A^p:B^q)/(pq)$ on average. In the doubling
step we will forge a longer list of $A$ systems at the expense of a few $B$ systems.
We will keep at least half of the original $B$ systems throughout the iteration.

For the information bound, put
\begin{align*}
 \kappa_A&=\max_{1\le t\le M} I(A^t:A_{t+1}\cdots A_M B^N)_\rho,\\
 \kappa_B&=\max_{1\le t\le N} I(B^t:A^M B_{t+1}\cdots B_N)_\rho,\qquad
 \kappa=\min\{\kappa_A,\kappa_B\}.
\end{align*}
The complement of $B^t$ in the definition of $\kappa_B$ includes the other $B$ systems because some
of them may already have been used to forge $A$ systems. If $\rho_{B^N}=\rho_B^{\otimes N}$,
then $\kappa_B=I(A^M:B^N)_\rho$ by the chain rule.

\begin{theorem}[Two-sided de Finetti theorem]\label{thm:two-sided}
Let $\rho$ be a separately exchangeable state on $A^M B^N$. There is a finite ensemble
$(p_i,\sigma_i^A,\sigma_i^B)$ of states on $A$ and on $B$, with $\sum_i p_i\sigma_i^A=\rho_A$ and
$\sum_i p_i\sigma_i^B=\rho_B$, such that, simultaneously for all $1\le \ell\le M$ and $1\le k\le N$,
\begin{equation}\label{eq:two-sided}
 \Bigl\lVert\rho_{A^\ell B^k}-\sum_ip_i\,(\sigma_i^A)^{\otimes \ell}\otimes(\sigma_i^B)^{\otimes k}\Bigr\rVert_{\PPT}
 \ \le\ O\biggl(\sqrt{\frac{\ell(\ell-1)S(A)}M+\frac{k(k-1)S(B)}N+\frac{\ell k\kappa}{MN}}\biggr),
\end{equation}
where the PPT norm is taken with parties $A_1,\dots,A_\ell,B_1,\dots,B_k$.
\end{theorem}

We write
\[
 \tau_{\ell,k}=\sum_i p_i\,(\sigma_i^A)^{\otimes \ell}\otimes(\sigma_i^B)^{\otimes k}
\]
for the mixture in~\eqref{eq:two-sided}. The three terms of the bound account for pairs of $A$
systems, pairs of $B$ systems and pairs consisting of one system of each kind. For $\ell=k=1$ only
the third term remains.

\begin{corollary}[Bipartite case]\label{cor:two-bipartite}
Let $\rho_{AB}$ be a state that has a separately exchangeable extension $\rho$ to $A^MB^N$. There
is a separable state $\sigma_{AB}$, with the same marginals on $A$ and on $B$ as $\rho_{AB}$, such
that
\[
 \norm{\rho_{AB}-\sigma_{AB}}_{\PPT}\ \le\ O\biggl(\sqrt{\frac{\kappa}{MN}}\biggr),
\]
where $\kappa=\min\{\kappa_A,\kappa_B\}$ is computed for the extension $\rho$.
\end{corollary}

Indeed, $\sigma_{AB}=\tau_{1,1}$ has the stated properties. Since $\kappa_A\le2M S(A)$ and
$\kappa_B\le2N S(B)$ by Fact~\ref{lem:budget}, Theorem~\ref{thm:two-sided} implies
Theorem~\ref{thm:intro-two}, and Corollary~\ref{cor:two-bipartite} recovers the better
of the two one-sided bounds up to an absolute constant. By~\eqref{eq:norm-chain}, all these
bounds hold in particular for separable measurements and for fully interactive LOCC measurements.

\subsection{Doubling one list using two prefixes}\label{sec:two-doubling}

We prove~\eqref{eq:two-sided} with $\kappa_B$ in place of $\kappa$. Interchanging $A$ and $B$ gives the
bound with $\kappa_A$. We choose the direction once, before $\ell,k$ or the measurement are specified.

The proof follows Section~\ref{sec:definetti}. The doubling step,
Proposition~\ref{prop:two-doubling}, forges twice as many $A$ systems from prefixes that contain
systems of both kinds, and it uses up some of the $B$ systems. Corollary~\ref{cor:two-iterate}
iterates this step with a geometrically decreasing number of $B$ systems, so that at least half
of them remain. We then apply the de Finetti theorem in trace norm,
Proposition~\ref{prop:limit}, to the $A$ systems and Corollary~\ref{cor:ppt} to the remaining $B$
systems.

\begin{proposition}[Two-sided doubling step]\label{prop:two-doubling}
Let $\omega$ be a separately exchangeable state on $A^mB^n$ of the form
$\omega=(\Phi\otimes\id_{B^n})(\rho)$, where $\Phi$ is a channel from $A^M$ and $N-n$ of the $B$
systems of $\rho$ to $A^m$. Let $q\ge0$ be an integer with $3q\le n$, and put
\[
 p=\lceil m/6\rceil,\qquad g=\lceil 2m/3\rceil .
\]
There is a state $\omega'$ on $A^{2m}B^{n-3q}$ of the same form, with the following properties.
\begin{enumerate}
\item $\omega'$ is separately exchangeable and $\omega'_A=\omega_A^T$.
\item For all $0\le\ell\le\lceil m/2\rceil$ and $0\le k\le n-3q$, and for every PPT measurement
$\M$ with parties $A_1,\dots,A_\ell,B_1,\dots,B_k$,
\begin{equation}\label{eq:two-step}
 \norm{\M(\omega_{A^\ell B^k})-\M^{T_{A^\ell}}(\omega'_{A^\ell B^k})}_1
 \ \le\ \sqrt{6\left(\frac{\ell k\kappa_B}{p(q+1)}+\frac{2\ell(\ell-1)S(A)_\omega}p\right)} ,
\end{equation}
where the partial transpose is on all $\ell$ parties holding $A$ systems.
\end{enumerate}
\end{proposition}

\begin{proof}
\emph{Construction.} Form three disjoint groups, each with $p-1$ of the $A$ systems and $q$ of
the $B$ systems. In each group choose $a$ uniformly from $\{0,\dots,p-1\}$ and $b$ uniformly from
$\{0,\dots,q\}$, with all choices independent. Keep the prefix $C=A^aB^b$ and apply
\[
 \Lambda_{\omega_{A^g C}}\colon C\longrightarrow A^g .
\]
The template uses $g$ of the $A$ systems, disjoint from $C$, and exists since $p-1+g\le m$.
As in Proposition~\ref{prop:doubling}, the template specifies the channel, and only the prefix
is an input to it. An empty prefix is allowed, including when $m=1$ or $q=0$. Permute the $3g$
outputs uniformly at random and keep $2m$ of them. Keep also the $B$ systems outside the three
groups, of which there are $n-3q$, and discard everything else. Let $\omega'$ be the state so
obtained.

This construction is a channel acting on the $A$ systems and on the $3q$ $B$ systems of the
groups, so $\omega'$ has the stated form. The state $\omega'$ is separately exchangeable, by the
random permutation of the outputs and because nothing acts on the remaining $B$ systems, and
$\omega'_A=\omega_A^T$ by Proposition~\ref{prop:channel}.

\emph{Hybrid.} Fix $\ell$, $k$ and $\M$ as in item~2. The state $\omega'_{A^\ell B^k}$ is an
average over the selections of $\ell$ of the forged outputs before the random permutation. By
convexity of the norm it suffices to fix such a selection, together with $k$ of the remaining $B$
systems, and to bound the expectation of the distance over the prefix lengths. We use
the hybrid of Proposition~\ref{prop:doubling}, forging the selected outputs of one group
at a time and transposing the measurement on those parties. For the outputs yet to be forged
we use distinct original $A$ systems outside the three groups. There are enough of them since
$3(p-1)<m/2$. All the measurements of the hybrid are PPT, and the distance in item~2 is at most
the sum of the costs of the three groups.

\emph{The cost of one group.} Suppose the current group contributes $u>0$ of the selected
outputs. Let $U$ be the $u$ original $A$ systems standing in for them, $V$ the other $\ell-u$
selected $A$ systems in the hybrid, and $W$ the $k$ selected $B$ systems. By the sublist
property, the forging channel restricted to these $u$ outputs is the channel built from the
marginal on $UC$. Merging $U$ into one party and $VW$ into another,
Lemma~\ref{lem:ppt-forging} and Pinsker's inequality bound the cost in $\ell_1$ distance by
$\sqrt{2I(U:VW\mid C)}$. We split the information as
\begin{equation}\label{eq:two-split}
 I(U:VW\mid C)=I(U:W\mid A^a B^b)+I(U:V\mid A^a B^b W).
\end{equation}

\emph{Pairs of different kinds.} The first term is zero for $k=0$. For $k\ge1$, trace out
$V$, so the channels applied to earlier groups have no effect. By separate exchangeability
we may take
$U=A_{a+1}\cdots A_{a+u}$ and $W=B_{b+1}\cdots B_{b+k}$ in $\omega$. Expanding both lists
by the chain rule gives a sum over a $u$ by $k$ rectangle of the terms in~\eqref{eq:double-chain}.
When we sum over $a,b$, each term occurs in at most $uk$ rectangles. Hence
\begin{equation}\label{eq:two-cross}
 \Exp_{a,b} I(U:W\mid A^a B^b)
 \ \le\ \frac{uk}{p(q+1)} I(A^{p-1+u}:B^{q+k})_\omega
 \ \le\ \frac{uk \kappa_B}{p(q+1)} .
\end{equation}
Indeed, the $q+k$ systems on the right are untouched $B$ systems of $\rho$, and the $A$ systems
of $\omega$ are produced by the channel $\Phi$ acting on the other systems of $\rho$. The last
inequality therefore follows by data processing.

\emph{Pairs of the same kind.} Fix $b$ and all choices in the other groups. The state of
$V,B^b,W$ and the $p-1+u$ available $A$ systems is independent of $a$ and exchangeable on
those $A$ systems. As in Section~\ref{sec:doubling}, each term of the chain rule occurs in
at most $u$ windows. Thus
\begin{align*}
 \Exp_a I(U:V\mid A^a B^b W)
 &\le \frac up I(A^{p-1+u}:V\mid B^b W)\\
 &\le \frac{2u}p S(V)\ \le\ \frac{2u(\ell-u)}p S(A)_\omega.
\end{align*}
The second inequality follows by including $B^bW$ in the first argument and applying
Fact~\ref{lem:budget}. Each system of $V$ has marginal $\omega_A$ or $\omega_A^T$, and these
have the same entropy.

\emph{Summing.} Average over the prefix lengths. By concavity of the square root, the triangle
inequality over the three groups and Cauchy--Schwarz, we obtain~\eqref{eq:two-step}, since the
numbers $u$ sum to $\ell$ and the sum of $u(\ell-u)$ is at most $\ell(\ell-1)$.
\end{proof}

\begin{corollary}[Iteration]\label{cor:two-iterate}
Let $\rho^{(0)}=\rho$, and for $j\ge0$ let $\rho^{(j+1)}$ be obtained from $\rho^{(j)}$ by
Proposition~\ref{prop:two-doubling} with $m=2^jM$ and
\[
 q=q_j=\left\lfloor\frac{N}{24}\left(\frac34\right)^j\right\rfloor .
\]
Then every $\rho^{(j)}$ has at least $\lceil N/2\rceil$ of the $B$ systems, and for every even $j$
we have $\rho^{(j)}_A=\rho_A$ and, for all $0\le\ell\le\lceil M/2\rceil$ and
$0\le k\le\lceil N/2\rceil$,
\begin{equation}\label{eq:two-iteration}
 \norm{\rho_{A^\ell B^k}-\rho^{(j)}_{A^\ell B^k}}_{\PPT}
 \ \le\ O\biggl(\sqrt{\frac{\ell(\ell-1)S(A)}M+\frac{\ell k\kappa_B}{MN}}\biggr).
\end{equation}
\end{corollary}

\begin{proof}
At step $j$ we have $p=\lceil 2^jM/6\rceil$, and the choice of $q_j$ ensures that
\begin{equation}\label{eq:two-lengths}
 3\sum_{j\ge0}q_j\le\frac N2,\qquad
 p(q_j+1)\ge\frac{MN}{144}\left(\frac32\right)^j .
\end{equation}
The first inequality ensures that we can carry out every step and that at least
$\lceil N/2\rceil$ of the $B$ systems remain, so that item~2 of
Proposition~\ref{prop:two-doubling} applies at every step to all $\ell\le\lceil M/2\rceil$
and $k\le\lceil N/2\rceil$. The second gives a geometrically growing lower
bound on the number of choices for the pair of prefix lengths. The entropy $S(A)$ does not
change, as $S(\rho_A^T)=S(\rho_A)$. By~\eqref{eq:two-lengths} and $p\ge 2^j M/6$, the two
contributions to the distance in~\eqref{eq:two-step} are bounded by geometric sequences with
ratios $\sqrt{2/3}$ and $1/\sqrt2$, respectively. As in Corollary~\ref{cor:iterate}, the
measurements are alternately $\M$ and $\M^{T_{A^\ell}}$, all PPT, and the partial transposes
cancel after an even number of steps.
\end{proof}

\subsection{Proof of Theorem~\ref{thm:two-sided}}

\begin{proof}
\emph{The limit on the $A$ systems.} Let $\rho^{(j)}$ be the states of
Corollary~\ref{cor:two-iterate}. The number of $B$ systems eventually stays fixed at
$n_*=N-3\sum_{j\ge0}q_j\ge\lceil N/2\rceil$, since $q_j$ is eventually zero. Apply
Proposition~\ref{prop:limit} with $B^{n_*}$ in the role of $A$, the $A$ systems, of which
there are $2^jM$, as the exchangeable list, and $\lceil M/2\rceil$ of them retained. Passing to a
subsequence of even $j$ as in Section~\ref{sec:proofmain}, we obtain a finite ensemble giving
\[
 \psi_{\ell,k}=\sum_w p_w\,(\sigma_w^A)^{\otimes \ell}\otimes(\psi^w)_{B^k},\qquad
 \sum_w p_w\sigma_w^A=\rho_A,\qquad \sum_w p_w\psi^w=\rho_{B^{n_*}},
\]
where each $\psi^w$ is a state on $B^{n_*}$. We may average each $\psi^w$ over permutations
of these systems, since the limit is invariant under them. By taking marginals of this one
limit,~\eqref{eq:two-iteration} holds with $\psi_{\ell,k}$ in place of $\rho^{(j)}_{A^\ell B^k}$
for all $0\le\ell\le\lceil M/2\rceil$ and $0\le k\le\lceil N/2\rceil$.

\emph{The remaining $B$ systems.} For each $w$ apply Corollary~\ref{cor:ppt} to $\psi^w$ with
trivial $A$. Combine the resulting ensemble with the label $w$ to obtain $\tau_{\ell,k}$.
The averages on both sides are exact. For $k=0$ we have $\psi_{\ell,0}=\tau_{\ell,0}$. For a fixed
$w$, preparing $(\sigma_w^A)^{\otimes \ell}$ in a PPT measurement leaves a PPT measurement on
the $B$ systems, since transposing any subset of the $B$ systems commutes with this preparation.
Thus for $1\le k\le\lceil N/2\rceil$, by convexity of the norm and concavity of the square root
and of entropy,
\[
 \norm{\psi_{\ell,k}-\tau_{\ell,k}}_{\PPT}
 \ \le\ 24\sqrt3\sum_w p_w\sqrt{\frac{k(k-1)S(B)_{\psi^w}}{n_*}}
 \ \le\ 24\sqrt6\,\sqrt{\frac{k(k-1)S(B)}N}.
\]
By the triangle inequality, this proves~\eqref{eq:two-sided} for $\ell\le\lceil M/2\rceil$ and
$k\le\lceil N/2\rceil$.

\emph{Larger marginals.} Use the same ensemble for all $\ell,k$. If $\ell>\lceil M/2\rceil$, then
for $\theta=\rho_{A^\ell B^k}$ or $\theta=\tau_{\ell,k}$,
\[
 D\bigl(\theta\,\big\|\,\rho_A^{\otimes \ell}\otimes\theta_{B^k}\bigr)
 =\ell S(A)+S(B^k)_\theta-S(A^\ell B^k)_\theta\le 2\ell S(A).
\]
As in Section~\ref{sec:proofmain}, Pinsker's inequality allows us to replace the $A$ systems
in both states by $\rho_A^{\otimes \ell}$ at total cost at most
$4\sqrt{\ell S(A)}\le4\sqrt{2\ell(\ell-1)S(A)/M}$. By the preparation argument above, it remains to
compare the two $B$ marginals, which is the case $\ell=0$. If $k>\lceil N/2\rceil$, make the
same reduction on the $B$ systems. If both inequalities hold, apply the two reductions in
succession.
\end{proof}

\end{document}